# Calibrated Bounds for Virtual Population Predictions in Model-Informed Drug Development

Lin Wang[1], Nan Miles Xi[2]

[1]Department of Statistics, Purdue University, West Lafayette, Indiana, USA

[2]Independent researcher, West Lafayette, Indiana, USA

**Correspondence:** Lin Wang. Email: linwang@purdue.edu

# Abstract

Virtual populations of mechanistic models inform dosing and combination decisions in drug development. Many weightings of a simulated pool reproduce the same trial summaries yet disagree about untested regimens. We bound a prediction over all reweighted populations that fit the calibration data and stay within a deviation limit of a reference population. Linear or conic programs give the bounds and the populations that attain them. Calibrating the limit on $K$ past extrapolation problems gives coverage of at least $K/(K + 1)$ for the observed outcome of an exchangeable new problem. A two-level model handles differences between trials. A design rule ranks candidate studies. In a published pharmacokinetic and pharmacodynamic model of alirocumab, calibrated bounds contained 11 of 12 held-out outcomes from six trials, against 9 for error bands with the same guarantee and similar width. They contained all 7 outcomes from four trials that the model never used. In a quantitative systems pharmacology model of atopic dermatitis, we capped each weight at twice its reference value without calibration. Populations that fit all 136 calibration targets at least as closely as the reference population put the response rate to combined interleukin (IL)-13 and IL-22 blockade among dupilumab nonresponders between 0% and 43.8%. These bounds lie within 0.4 percentage points of those implied by the weight limit alone with the share of nonresponders fixed. Beyond that share, the calibration targets barely constrain this prediction. Calibrated bounds show how much of a prediction the data support and how much rests on the choice of population.

# 1 Introduction

Mechanistic models of drug action, from pharmacokinetic and pharmacodynamic (PK/PD) models to quantitative systems pharmacology (QSP) models, describe how patients with different physiological parameters respond to a drug. A virtual population is a set of simulated patients whose parameters are chosen or weighted so that simulated trial summaries match observed ones. It turns a mechanistic model into predictions for doses, regimens and combinations that no trial has tested. Such predictions are especially valuable for combinations, of which experiments and trials can test only a few.[1,2] At Sanofi, virtual asthma patients in a QSP model supported moving lunsekimig from a single-dose phase 1b study directly into phase 2b.[3] The M15 guideline of the International Council for Harmonisation (ICH) on model-informed drug development asks that simulations account for parameter and assumption uncertainties and that alternatives to key assumptions be considered.[4] For a virtual population, one such assumption is the population itself.

The data rarely determine that population. Calibration data are usually a few dozen arm-level summaries, such as mean responses and responder rates. The parameter distribution has many dimensions. Many populations therefore reproduce the same summaries equally well and still disagree about what has not been tested. Huang and colleagues name as an open question whether such alternative populations make consistent predictions.[5] Pitoy and colleagues generated virtual populations for the phase 3 ICARIA-MM trial of isatuximab with three methods. Two of them gave non-overlapping 95% prediction intervals for the hazard ratio, 0.42 to 0.61 and 0.62 to 0.8, against an observed 0.61.[6] The QSP model of atopic dermatitis (AD) published by Miyano and colleagues shows how large the disagreement can be.[7] EASI-75 denotes an improvement of more than 75% in the Eczema Area and Severity Index (EASI). The model’s main prediction was that 21.6% (95% interval 17.4% to 25.5%) of patients who do not reach EASI-75 on dupilumab (dupilumab nonresponders) would reach it with combined interleukin (IL)-13 and IL-22 blockade. Virtual populations that fit each of the model’s 136 calibration targets at least as closely as a reference population drawn from the published distribution put this percentage anywhere from 0% to 43.8% when no virtual patient may carry more than twice its reference weight (Section 4.2). Two hundred random restarts spanned only 18.1% to 23.3%, even with the same weight limit and slightly looser fit tolerances.

Standard workflows calibrate one population with a selection or prevalence-weighting algorithm[8,9] and summarize uncertainty by resampling virtual patients from it,[10,11] which reflects sampling within one population. Others generate a finite set of alternative populations by random restarts,[12,13] which explores good fits without bounding them. Bayesian and nonlinear mixed-effects analyses describe uncertainty within an assumed parametric family for the parameter distribution.[14] Two recent works use linear programming to compute bounds over all virtual populations compatible with calibration targets, with a cap on the weights chosen by the analyst.[15,16] Neither calibrates the cap nor tests the bounds on held-out trials. Our bounds are an instance of partial identification.[17,18] Our deviation limit bounds the density ratio, as in sensitivity analysis for observational studies.[19-21] Table 1 summarizes how these approaches differ.

Section 2.1 bounds a prediction over all reweightings of a simulated pool that fit the calibration data and stay within a deviation limit of the reference population. The bounds are optimal values of linear or second-order cone programs, attained by two explicit populations that can be examined like any weighted sample. Section 2.2 sets the limit from past extrapolation problems in the same drug program. When the new problem is exchangeable with $K$ past ones, its observed outcome falls inside the calibrated bounds with probability at least $K/(K + 1)$. A two-level model for differences between trial populations (Section 2.3) also yields bounds for a trial with no data. Section 2.4 treats sampling error and ranks candidate studies by how much they would narrow the bounds. We evaluate the method by simulation (Section 3) and apply it to two published models (Section 4), an alirocumab PK/PD model with held-out outcomes from six trials[22] and the AD QSP model.

# 2 Methods

## 2.1 Bounds over reweighted virtual populations

Let a mechanistic model map a parameter vector $\theta$ and a design, which fixes the dose, regimen, background therapy and time of measurement, to a patient-level outcome. We draw a pool of $N$ virtual patients $\theta_1, \ldots, \theta_N$ from a reference distribution $P_0$ and simulate every virtual patient under every design of interest. A virtual population is a weight vector $w$ in the simplex $\Delta_N = \{w: w_i \geq 0, \sum_i w_i = 1\}$. The reference population has $w_i = 1/N$. The calibration data are $J$ summaries $m_1, \ldots, m_J$ with standard errors $s_1, \ldots, s_J$, for example the mean percent change in low-density lipoprotein cholesterol (LDL-C) in a trial arm or the percentage of patients reaching EASI-75. A population predicts summary $j$ by the weighted average $g_j(w) = \sum_i w_i \, g_{ij}$, where $g_{ij}$ is the simulated value of summary $j$ for virtual patient $i$. The prediction target is a weighted mean $\psi(w) = \sum_i w_i \, h_i$ of patient-level values $h_i$, such as the mean response under an untested regimen, or a ratio $\psi(w) = \sum_i w_i \, a_i / \sum_i w_i \, b_i$ of two such means, such as the response rate to a combination among patients who do not respond to a single drug.

We use two forms of the fit constraint. The box form requires $|g_j(w) - m_j| \leq \tau_j$ for every summary, with given tolerances $\tau_j$. It suits summaries that need separate tolerances, as in the AD application. Noisy arm-level summaries, as in the alirocumab application, suit the likelihood-ratio (LR) form, which treats the summaries jointly. Let $e(w)$ be the vector of residuals $g_j(w) - m_j$ and $V$ their covariance matrix, which is diagonal with entries $s_j^2$ when the summaries come from independent arms. With $Q(w) = e(w)^\top V^{-1} e(w)$, the LR form admits every population with

$$Q(w) \leq Q_{\min}(\Gamma) + z^2, \qquad z = 1.96,$$

where $Q_{\min}(\Gamma)$ is the smallest value of $Q$ among populations that satisfy the deviation limit defined below. When $Q_{\min}(\Gamma)$ exceeds the 95% quantile of $\chi_J^2$, we report the data as incompatible with the model at that limit.

The fit alone leaves the weights nearly free, because $J$ is small relative to $N$. A deviation limit bounds how far a population may move from the reference. The one-sided limit requires $Nw_i \leq \Gamma$ for every $i$, with $\Gamma \geq 1$. The two-sided limit requires $\Lambda^{-1} \leq Nw_i \leq \Lambda$, with $\Lambda \geq 1$. Write $\mathcal{W}(\Gamma)$ for the set of weights that satisfy the limit and the fit constraint. The bounds are

$$\psi^-(\Gamma) = \min_{w \in \mathcal{W}(\Gamma)} \psi(w), \qquad \psi^+(\Gamma) = \max_{w \in \mathcal{W}(\Gamma)} \psi(w).$$

We call minimizing and maximizing weight vectors $w^-$ and $w^+$ extreme populations. Proofs of all propositions are in Supporting Information A. Both limits have a direct reading.

**Proposition 1** (Reading the deviation limit). *Let $P_N$ be the reference population on the pool and $P_w$ the population with weights $w$. (a) $Nw_i \leq \Gamma$ for all $i$ if and only if $P_N = \Gamma^{-1} P_w + (1 - \Gamma^{-1})R$ for some population $R$ on the pool. Equivalently, $P_w$ is the distribution of a subpopulation that makes up at least a fraction $1/\Gamma$ of the reference population, where a virtual patient may be included in part. (b) $\Lambda^{-1} \leq Nw_i \leq \Lambda$ for all $i$ if and only if $P_N = \Lambda^{-1} P_w + (1 - \Lambda^{-1})R$ and $P_w = \Lambda^{-1} P_N + (1 - \Lambda^{-1})R'$ for some populations $R$ and $R'$ on the pool.*

Limits of $\Gamma = 2$ and $\Gamma = 5$ therefore admit any subpopulation that contains at least a half or a fifth of the reference population. For subgroups defined by observable characteristics, clinical experts can judge a limit in these terms. Under the two-sided limit, every admissible population is a mixture that gives the reference population a weight of at least $1/\Lambda$. No group of virtual patients can then be removed entirely. Bounded weight ratios also define the worst-case subpopulations of distributionally robust learning and the biased-sampling model of Sahoo, Lei and Wager.[23,24]

With the box form and a mean target, the bounds are the optimal values of two linear programs (LPs) in $N$ variables with $J$ two-sided constraints. With the LR form, they are optimal values of second-order cone programs. A ratio target reduces to a sequence of such problems by Dinkelbach’s method.[25] We assume that the denominator $\sum_i w_i b_i$ is positive for every admissible population. In the AD application, it is the share of dupilumab nonresponders, which is at least 34% at every limit up to 5. Proposition 2 describes the extreme populations. It uses the fit set $C$, the set of summary vectors that the fit constraint allows, and its support function $\sigma_C(\lambda) = \sup_{u \in C} \lambda^\top u$. The conditional value at risk

$$\mathrm{CVaR}_\Gamma(c) = \min_{\eta} \left\{ \eta + \frac{\Gamma}{N} \sum_{i=1}^{N} (c_i - \eta)_+ \right\},$$

with $x_+ = \max(x, 0)$, is the mean of the largest fraction $1/\Gamma$ of the values $c_1, \ldots, c_N$.[26]

**Proposition 2** (Structure of the bounds). *Consider the one-sided limit, a mean target and a fit set $C$ that is closed, convex and bounded, such as the box or the LR ellipsoid with $Q_{\min}(\Gamma)$ held fixed. Suppose that $\mathcal{W}(\Gamma)$ is not empty. Let $h = (h_1, \ldots, h_N)^\top$ and let $G$ be the $N \times J$ matrix with rows $g_i^\top = (g_{i1}, \ldots, g_{iJ})$. (a) Every value between $\psi^-(\Gamma)$ and $\psi^+(\Gamma)$ is the prediction of some population in $\mathcal{W}(\Gamma)$. For a fixed fit set, the bounds cannot narrow as $\Gamma$ increases. (b) $\psi^+(\Gamma) = \inf_{\lambda \in \mathbb{R}^J} \{\sigma_C(\lambda) + \mathrm{CVaR}_\Gamma(h - G\lambda)\}$. The infimum is attained under the box form and under the LR form when $V$ is positive definite. If it is attained at $\lambda^*$ and $\eta^*$ attains the minimum in $\mathrm{CVaR}_\Gamma(h - G\lambda^*)$, every extreme population $w^+$ puts weight $\Gamma/N$ on every virtual patient with* $h_i - g_i^\top \lambda^* > \eta^*$ *and weight 0 on every patient with* $h_i - g_i^\top \lambda^* < \eta^*$*. Under the box form, some* $w^+$ *has at most* $J + 1$ *weights strictly between 0 and* $\Gamma/N$*.*

By part (a), the bounds are the exact range of predictions over admissible populations, given the pool, the limit and the fit constraint. Part (b) shows that an extreme population keeps the virtual patients with the highest values of the score $h_i - g_i^\top \lambda^*$, in which the multipliers $\lambda^*$ account for the fit constraint. Figure 1(a) shows the extreme populations in a toy model. The two-sided limit gives the same structure with weights $\Lambda/N$ and $1/(\Lambda N)$ in place of $\Gamma/N$ and 0. Under the LR form, the threshold $Q_{\min}(\Gamma) + z^2$ can fall as $\Gamma$ grows. The LR bounds therefore need not widen monotonically in $\Gamma$. For a mean target, a finite pool tends to understate the width of the bounds when the fit set does not depend on the pool (Supporting Information A.3).[27] Because the fit set depends on the pool in both applications, Supporting Information B.4 checks the effect of the pool empirically.

Because the extreme populations are weighted samples of the pool, we diagnose them by the standardized difference in the mean of each parameter and the effective sample size $1/\sum_i w_i^2$ as a percentage of $N$.[28] An absolute standardized difference above 0.1 is a common sign of imbalance.[29]

In the AD application, each LP has 100,000 variables and 136 two-sided constraints. On one processor thread, a dedicated interior-point method computed a bound in a median of 3.6 seconds for a weighted mean and 10.2 seconds for a ratio target. Supporting Information B describes the solvers and checks them against independent computations, including the general-purpose solver HiGHS.[30]

## 2.2 Calibrating the deviation limit on past extrapolation problems

The fit to the calibration data can identify the smallest limit at which the data fit within a chosen tolerance, as the one-standard-error rule of Section 3 does. It cannot detect deviations that leave the fit unchanged, which are the deviations that matter where the model extrapolates. Drug programs usually contain past extrapolation problems that show how far a model can go wrong there. In each such problem, a model fitted to one part of a trial’s data, for example its arms dosed every 2 weeks (Q2W), was later compared with an outcome under a different design, for example an arm dosed every 4 weeks (Q4W). Problem $k = 1, \ldots, K$ supplies calibration data $D_k$, a target $\psi_k$ and an estimate $Y_k$ of the target with standard error $\sigma_k$.

Fix a grid $1 \leq \gamma_1 < \cdots < \gamma_L$ and let $B_k(\gamma) = [\psi_k^-(\gamma), \psi_k^+(\gamma)]$ be the bounds from $D_k$ alone. Problem $k$ meets the inside criterion at $\gamma$ if $Y_k \in B_k(\gamma)$. It meets the compatible criterion if $B_k(\gamma)$ intersects the 95% confidence interval $Y_k \pm 1.96\sigma_k$. A problem with several outcomes meets a criterion only if all its outcomes do. The limit needed by problem $k$, written $\Gamma_k^*$, is the smallest grid value $\gamma$ such that the criterion holds at every grid value of at least $\gamma$, with $\Gamma_k^* = \infty$ if the criterion fails at $\gamma_L$. Requiring every larger grid value makes the event $\Gamma_k^* \leq \gamma$ monotone in $\gamma$, even though the LR bounds need not be monotone. The calibrated limit is $\hat{\Gamma} = \max_{k \leq K} \Gamma_k^*$ (Figure 1(b) and (c)). We use the inside criterion by default. The compatible criterion is looser. Section 3 shows that it often misses the true mean.

**Proposition 3** (Calibration guarantee). *Let $\Gamma_{K+1}^*$ be the limit needed by a new problem. Suppose that $\Gamma_1^*, \ldots, \Gamma_{K+1}^*$ are exchangeable. Then $\Pr(\Gamma_{K+1}^* \leq \hat{\Gamma}) \geq K/(K+1)$. When $\hat{\Gamma}$ is finite, $\Gamma_{K+1}^* \leq \hat{\Gamma}$ implies that the new problem meets the criterion at $\hat{\Gamma}$. If the whole range of the outcome is reported when $\hat{\Gamma} = \infty$, the reported interval therefore meets the criterion with probability at least $K/(K+1)$. The same bound holds for the error band $\hat{y}_{K+1,j} \pm \max_{k \leq K} A_k$* *around point predictions $\hat{y}_{kj}$, where $A_k = \max_j |Y_{kj} - \hat{y}_{kj}|$ is the largest absolute error over the outcomes $j$ of problem $k$, when $A_1, \ldots, A_{K+1}$ are exchangeable.*

The proof is the rank argument of conformal prediction, applied to the nested criteria indexed by $\gamma$.[31-33] The guarantee is marginal over problems. Coverage concerns the observed estimate $Y_{K+1}$, which includes sampling error. Exchangeability is the key assumption. It is doubtful, for example, when the new problem extrapolates much farther than the past ones. When $\hat{\Gamma} = \infty$, the bounds at $\gamma_L$ carry no guarantee.

Proposition 3 also covers a simpler competitor. We define the single calibrated population as the population with the largest effective sample size among those that fit each summary within 1.96 standard errors, with no deviation limit. Its point prediction plus or minus the largest past absolute error is split conformal prediction with the past problems as the calibration set.[32] This error band answers the same question with the same guarantee. Given the past problems, its width does not depend on the new problem’s own data.

For a decision of the form $\psi \geq c$, the bounds settle the decision at $\gamma$ when $B(\gamma)$ lies entirely in $[c, \infty)$ or entirely below $c$ and leave it undetermined otherwise. The tipping point $\Gamma^\dagger$ of a conclusion is the largest grid value $\gamma$ such that the bounds exclude the opposite conclusion at every grid value up to $\gamma$. A conclusion with $\Gamma^\dagger \geq \hat{\Gamma}$ holds at the calibrated limit. Tipping points play the role of breakdown frontiers in sensitivity analysis.[34]

## 2.3 Differences between trial populations

Fitting one population to several trials assumes that all trials sample patients from a common parameter distribution. In the alirocumab application, no single population fits all trials within sampling error (Section 4.1). The two-level model caps how far each trial population can shift from a shared base population. The base population $\omega \in \Delta_N$ satisfies the one-sided limit $N\omega_i \leq \Gamma_0$. Each trial $t = 1, \ldots, T$ has a population $q^t \in \Delta_N$ with $q_i^t \leq \Gamma_B\, \omega_i$. By Proposition 1, each trial population is a subpopulation that makes up at least a fraction $1/\Gamma_B$ of the base. Each trial population must fit the summaries of its own trial. Under the LR form, the constraint of Section 2.1 applies to the sum $Q = \sum_t Q_t\,(q^t)$ of the trial statistics. We assess the joint fit by a $\chi^2$ test of its minimum at level 0.05, with degrees of freedom equal to the number of summaries. For a pair $(\Gamma_0, \Gamma_B)$ that admits the true trial populations, the test rejects with probability at most about 0.05.

A new trial without data has a population $q^{\text{new}}$ with $q_i^{\text{new}} \leq \Gamma_B\, \omega_i$, where the base population $\omega$ must remain compatible with the observed trials. Its bounds follow by optimizing over $\omega$, $q^1, \ldots, q^T$ and $q^{\text{new}}$ jointly. The calibration of Section 2.2 gives a pair with a guarantee for these bounds. Each past problem is treated in turn as a new trial without data, with the two-level model fitted to the other trial populations. With the pairs of the grid ordered by $\Gamma_B$ and then by $\Gamma_0$, the needed pairs and the calibrated pair $(\hat{\Gamma}_0, \hat{\Gamma}_B)$ follow as in Section 2.2, with the full range reported when no pair suffices. The rank argument of Proposition 3 then gives marginal coverage of at least $K/(K + 1)$ for an exchangeable new trial’s observed outcomes.

**Proposition 4** (Two-level model). *(a) Under the box form and for a mean target, when the admissible set is not empty, the bounds for a new trial are optimal values of LPs in* $(T + 2)N$ *variables and are attained by explicit base and trial populations. (b) Every trial population satisfies the one-sided limit* $\Gamma_0\Gamma_B$ *relative to the reference. (c) At* $\Gamma_B = 1$ *every trial population equals the base. The new-trial bounds then reduce to the single-population bounds at* $\Gamma = \Gamma_0$. *Under the box form, the new-trial bounds cannot narrow as* $\Gamma_0$ *or* $\Gamma_B$ *increases.*

Parts (b) and (c) place the model between two extremes. At $\Gamma_B = 1$ all trials share one population. As $\Gamma_B$ grows, the observed trials constrain the new trial less. By part (b), its bounds always lie within those from the deviation limit $\Gamma_0\Gamma_B$ alone.

## 2.4 Sampling error and the choice of the next study

The box form takes the calibration summaries as given. Under the LR form, sampling error enters through the threshold $Q_{\min}(\Gamma) + z^2$. This construction has the structure of the strict bounds intervals of Rust and Burrus.[35] For multipliers $\lambda$ fixed before the data are seen and normal summaries, the dual objective of Proposition 2(b) is a one-sided confidence bound for the corresponding end of the identified set defined below, with level at least 97.5% (Supporting Information A.6). The LR bounds choose the multipliers from the data. Batlle and colleagues showed that the conjectured coverage of strict bounds fails in general.[36] We therefore assess the coverage of the LR form by simulation (Section 3). Projecting a confidence region for the summaries gives guaranteed coverage at the cost of width.

**Proposition 5** (Projection). *Let $\mu$ be the vector of true summaries and $\mathcal{R}$ a region with $\Pr(\mu \in \mathcal{R}) \geq 1 - \alpha$. Let $\psi^-(\mu)$ and $\psi^+(\mu)$ be the bounds when the fit constraint is $g(w) = \mu$, where $g(w) = (g_1(w), \ldots, g_J(w))^\top$. With probability at least $1 - \alpha$, the interval from $\min \psi(w)$ to $\max \psi(w)$, taken over weights that satisfy the deviation limit and $g(w) \in \mathcal{R}$, contains $[\psi^-(\mu), \psi^+(\mu)]$.*

We call the interval $[\psi^-(\mu), \psi^+(\mu)]$ the identified set, the range of predictions over admissible populations that reproduce the true summaries exactly. This guarantee comes entirely from the joint coverage of $\mathcal{R}$. The ellipsoid $\{u: (m - u)^\top V^{-1}(m - u) \leq \chi^2_{J,1-\alpha}\}$ has this coverage exactly when the summaries are normal with known covariance $V$ and approximately when they are means of large arms. Intervals that need to cover only the true value of the target can be shorter.[37,38]

We also compare candidate studies by how much they would narrow the bounds. For a candidate study with $n$ patients per arm, we compute its expected summaries under three populations that fit the current data, the two extreme populations for the target at the limit in use and a central population, the single calibrated population for alirocumab and the reference population for AD. For each of the three, we add the candidate’s expected summaries to the calibration data and recompute the bounds (Supporting Information B.3). The design rule ranks candidates by their worst-case width, the largest of the three widths. A candidate narrows the worst-case width only if its outcome differs between the extreme populations. The same idea underlies choosing experiments by the disagreement between models that fit the data equally well.[39]

# 3 Simulation study

We evaluated the calibration rule and the treatment of sampling error with the alirocumab model of Section 4.1, taking the first 20,000 virtual patients of its pool (Supporting Information B.1) as the reference population. Each simulated trial of the calibration study had three Q2W arms of 50, 100 and 150 mg with a statin and one Q4W arm of 300 mg, each with 30 patients and outcomes measured before the dose at week 12. In settings S1 and S2, the true population of each trial gave density ratio $\Gamma_t$ to the 30% of virtual patients with the highest value of a linear score of 10 standardized parameters and $(1 - 0.3\Gamma_t)/0.7$ to the rest, with $\Gamma_t$ drawn log-uniformly on $[1,3]$. The direction of the score was random for each trial in S1. In S2, it was a common direction of faster drug consumption, perturbed slightly and given a random sign for each trial. In S3, the true population mixed the reference with a fixed population that keeps every Q2W arm mean nearly at its reference value and has the smallest LDL-C reduction with 300 mg Q4W within a one-sided limit of 4. Its deviation is therefore nearly invisible in the Q2W data.

Each of 200 replicates per setting generated six trials. Each trial in turn served as the new problem, with the other five as past problems ($K = 5$, guarantee $5/6 \approx 83\%$), giving 1,200 new problems per setting. The bounds used the LR form. The decision was whether 300 mg Q4W reduces mean LDL-C by at least 50%. We compared the inside and compatible criteria with the error band of Section 2.2, an oracle that knows the true $\Gamma_t$, fixed limits of 2 and 3 and two rules that use only the new problem’s own Q2W data. The arm-holdout rule takes the smallest limit at which the bounds from each pair of Q2W arms contain the estimate of the third arm. The one-standard-error rule takes the smallest limit at which all three arm means fit within one standard error.

Both criteria met the guarantee of Proposition 3, each on its own measure. The bounds chosen by the inside criterion contained the observed estimate in 87.6% to 88.7% of new problems and the true mean in 98.2%, 96.7% and 94.6% in S1 to S3, with median widths close to those of the oracle (Table 2). In S3, the past problems show how large the common deviation can be, although the Q2W data do not reveal it. The bounds chosen by the compatible criterion intersected the 95% confidence interval of the observed estimate in 92.5% to 92.8% of new problems. With a median $\hat{\Gamma}$ of 1.25 in every setting, they contained the true mean in only 50.7%, 65.7% and 39.8%. The error band contained the true mean in 96.4%, 92.3% and 94.8% of new problems. It was narrower than the bounds and left fewer decisions undetermined in S1 and S3. In S2, it contained the true mean less often. The two within-trial rules gave the narrowest bounds apart from the compatible criterion. When trials deviated along a common direction, their coverage of the true mean fell, most of all in S3, to 83% and 77%. A fixed limit of 3 contained the true mean in 99% to 100% of new problems but left 73.6% to 87.3% of decisions undetermined.

Supporting Information D.4 gives details of the settings and reports four further versions of S1. In all of them, the bounds contained the true mean in 96.5% to 99.9% of new problems. When each new problem asked about 600 mg every 12 weeks (Q12W) at week 24, farther from the Q2W data than the past problems and therefore not exchangeable with them, the error band contained the true mean in 98.5%. It did so in only 93.2% when the true outcomes came from a model with a 20% lower Hill coefficient of inhibition and in 92.7% with 100 patients per arm. With $K$ from 2 to 20 past problems, the median width of the bounds grew from 10.3 to 18.7 percentage points.

A second simulation checked the treatment of sampling error when the true value of the target lies on the edge of the identified set at $\Gamma = 2$ (Supporting Information D.4). The relevant end of the LR bounds covered the true value in 94.4% to 98.2% of replicates, against a nominal 97.5%. The projection of Proposition 5, whose nominal level is 95%, covered it in 96.8% to 99.6% and was 14% to 20% wider than the LR bounds for the 300 mg Q4W target.

# 4 Applications

## 4.1 Alirocumab PK/PD model

Alirocumab is a monoclonal antibody against proprotein convertase subtilisin/kexin type 9 (PCSK9) that lowers LDL-C. Nolain and colleagues built a semi-mechanistic model of alirocumab, PCSK9 and LDL-C from a pooled analysis of phase 1 to 3 studies.[22] Its development data included two phase 2 trials with Q4W arms, DFI11565[40] and R727-CL-1003 (CL-1003).[41] We implemented the model from the published equations and parameter table (Supporting Information B.1). The reference population gives equal weights to 30,000 virtual patients drawn from the published distribution of between-patient variability. All calibration data and outcomes are arm-level mean percent changes in LDL-C from baseline with their standard errors, taken from the results posted on ClinicalTrials.gov (Supporting Information C.1). The bounds use the LR form. Widths are in percentage points.

Four trials supply five past extrapolation problems: DFI11565, CL-1003, the statin and no-statin strata of CHOICE I[42] and CHOICE II.[43] In each problem, the bounds were fitted to the problem’s Q2W arm means, measured before the dose at week 12. The targets were its Q4W outcomes. Figure 2 follows the bounds for 300 mg Q4W in DFI11565 as $\Gamma$ grows and shows $\Gamma_k^*$ for all five problems (Supporting Information D.1). The inside criterion gives values from 1.5 to 5 and $\hat{\Gamma} = 5$. The compatible criterion gives values from 1.25 to 2 and $\hat{\Gamma} = 2$. We use the inside criterion, which the simulation in Section 3 supports. By Proposition 3, the observed estimate of a sixth problem exchangeable with these five falls inside the calibrated bounds with marginal probability at least $5/6 \approx 83\%$.

The value $\hat{\Gamma} = 5$ rests on one problem. At $\Gamma = 4$, the upper end of the DFI11565 bounds for 300 mg Q4W was $-47.78\%$, 0.08 points below the observed $-47.7\%$. The calibrated limit moved to 3 without DFI11565, to 4 with baseline PCSK9 redrawn and to 7, 20 or $\infty$ under three alternative reference models (Supporting Information D.2). We therefore report bounds along the path of the limit, with $\hat{\Gamma}$ marked.

Fitted to the five Q2W arms of the phase 2 trials DFI11565, CL-1003 and DFI11566,[44] the bounds support five conclusions about regimens outside the calibration data at every limit up to at least twice $\hat{\Gamma}$. That 300 mg Q4W lowers LDL-C by at least 40% holds at every limit up to 50, the largest value tried. That 600 mg Q12W falls short of a 30% reduction holds up to a tipping point $\Gamma^\dagger$ of 20 (Supporting Information D.1).

Six trials give 12 held-out Q4W outcomes. Seven of them come from four trials that the original model never used. For CHOICE I and CHOICE II, the problems of the other trials gave $\hat{\Gamma} = 5$, with bounds fitted to the trial’s own Q2W arms. For NIPPON, a Japanese trial of 150 mg Q4W,[45] we set $\hat{\Gamma} = 5$ from the five past problems before examining its Q4W results and fitted the bounds to its 150 mg Q2W arm. MSC14864, an auto-injector study of 300 mg Q4W,[46] has no Q2W arm. Its bounds come from the two-level model of Section 2.3, at the pair of limits calibrated on the same five past problems. Figure 3 and Table 3 compare the bounds with error bands around the point predictions of the single calibrated population and of the published population model, represented by the reference population, each with the same guarantee as bounds at $\hat{\Gamma}$. Over all 12 outcomes, the bounds contained 11 and each band 9, with mean widths of 30.1, 28.5 and 29.5 points, respectively. Each outcome supports two decisions, whether LDL-C falls by at least 40% and whether it falls by at least 50%. Of the 24 decisions, the bounds and each band settled 4. Judged against the observed estimates, the bounds made no wrong decision, against 1 for the band of the single calibrated population and 4 and 5 for the point predictions, which settle every decision.

The four trials that the original model never used gave a cleaner test. The bounds contained all 7 of their outcomes with a mean width of 26.9 points and settled 3 of their 14 decisions. Both bands also contained all 7. Their width of 33.2 points was set by an error of 16.6 points in CL-1003. They settled 1 and 2 of the 14 decisions, respectively. The 7 outcomes come from five arms. With all five arms inside, the exact 95% confidence interval for the rate of containment is 48% to 100%. Under five alternative sets of past problems, the bounds contained 6 or 7 of the 7 outcomes (Supporting Information D.2). For the two trials used to build the original model, with $\hat{\Gamma}$ of 3 for DFI11565 and 5 for CL-1003 from the problems of the other trials, the bounds contained 4 of the 5 outcomes and each band 2. The miss, 300 mg Q4W in DFI11565 at $-47.7\%$, lay 0.7 points above the upper end of $-48.4\%$, well within its standard error of 3.2 points. Both bands missed all three outcomes of CL-1003. The bounds for CL-1003, fitted to its single Q2W arm, were 42 to 50 points wide and contained all three. The width of the bounds thus follows how strongly a trial’s own data constrain the target.

Trial populations differ. One virtual population shared by the seven trial populations of DFI11565, CL-1003, DFI11566, MONO,[47] CHOICE I (two strata) and CHOICE II could not fit their 18 Q2W and Q4W outcomes even at $\Gamma = 30$ ($Q_{\min} = 34$ against $\chi^2_{18}$, $P = 0.013$). The two-level model of Section 2.3 absorbs such differences. Fitted to the 25 Q2W outcomes of 23 trial populations in 20 trials, it was rejected at every $\Gamma_0$ up to 5 when $\Gamma_B$ was 1 or 1.25 (Supporting Information D.2). We then treated NIPPON and MSC14864 as new trials without data of their own, with the model fitted to the other trials (Supporting Information B.2). The pair calibrated on the five past problems is $(\hat{\Gamma}_0, \hat{\Gamma}_B) = (1.25,2)$. Like $\hat{\Gamma} = 5$, it rests on one problem (Supporting Information D.2). At this pair, the bounds were $-58.6\%$ to $-22\%$ and $-61.8\%$ to $-34.5\%$ for the two NIPPON outcomes and $-74.1\%$ to $-38\%$ for MSC14864 (Figure 4(a)). All three contained the observed estimates of $-43.8\%$, $-54.2\%$ and $-58.6\%$. One shared population at $\Gamma = 3$, which the data reject, gave bounds less than 5 points wide that contained none of them. Each end lay within 0.2 points of the bounds from the deviation limit $\Gamma_0\Gamma_B = 2.5$ alone. For a trial without data, the other trials thus act mainly through the calibration of the pair.

Arms actually run show how added data narrow the bounds. In CL-1003, adding its 150 mg and then its 200 mg Q4W arm to its Q2W arm narrowed the bounds for 300 mg Q4W at $\Gamma = 5$ from 42.1 to 29.2 and then 21.9 points. Every set of bounds contained the observed $-42.5\%$ (Figure 4(b)). Looking forward from the 150 mg Q2W arm of DFI11565 at $\Gamma = 5$, the design rule ranked a 200 mg Q4W arm first of four candidate studies for 300 mg Q4W. With 30, 100 and 300 patients, it would narrow the current width of 34.6 points by 40%, 50% and 55%. For 600 mg Q12W, the best candidate was a 300 mg arm every 8 weeks, which would narrow the bounds by 52% to 69%, against at most 39% for Q4W arms (Supporting Information D.1).

Changes to 16 structural parameters that kept the model compatible with the calibration data moved the ends of the bounds for 300 mg Q4W at $\hat{\Gamma} = 5$ by at most 2.2 points, against as much as 12.5 points for the prediction of the reference population (Supporting Information D.2). For 600 mg Q12W, lowering the half-maximal inhibitory concentration by 20% moved the lower end down by 15.8 points. The conclusion that 600 mg Q12W falls short of a 30% reduction then no longer held at $\hat{\Gamma} = 5$. The bounds for this far extrapolation depend on a structural parameter that the calibration data leave uncertain.

## 4.2 QSP model of atopic dermatitis

The QSP model of Miyano and colleagues links T-helper cell subsets and immune mediators to the EASI score through 51 patient-level parameters, whose logarithms the published virtual population draws independently from normal distributions.[7] Its 136 calibration targets are the mean and second moment of EASI and 12 biomarkers at baseline and the mean EASI and EASI-75 rate at 55 drug-weeks of placebo and nine drugs. We derived both efficacy targets of each drug-week from values read from figures of the preprint of the original study[48] (Supporting Information C.2). The EASI-75 targets are therefore derived values, not response rates reported by the trials. We reimplemented the model, checked it against the authors’ code and drew 100,000 virtual patients from the published distribution, which form the reference population with equal weights (Supporting Information B.1). The headline quantity is the week-24 EASI-75 rate under combined IL-13 and IL-22 blockade among dupilumab nonresponders. The reference population predicts it at 21.7%, against the published 21.6%.

We used the box form. The tolerance for each target is the larger of the reference population’s absolute residual and 0.25 standard errors. The bounds therefore range over populations that fit every target about as closely as the reference population or more closely. At every limit, the reference population itself stays admissible. Tolerances equal to the reference residuals, which admit only populations that fit each target at least as closely as the reference population, gave the same bounds to one decimal from $\Gamma = 1.25$ to 3. At each limit checked, tolerances that do not depend on the pool admitted no population on all 136 targets and, without the early efficacy targets, gave bounds that contained those of Figure 5(a) (Supporting Information D.3).

Figure 5(a) shows the bounds on the headline quantity. With a one-sided limit, they were 13.8% to 23.9% at $\Gamma = 1.1$, 2.6% to 27.2% at 1.25, 0% to 43.8% at 2 and 0% to 65.4% at 3. With a two-sided limit, which keeps every virtual patient, they were 10.9% to 43.5% at $\Lambda = 2$. Three other intervals lie inside the bounds at $\Gamma = 1.25$. They are the published interval of 17.4% to 25.5%, the interval of 18% to 26.5% from resampling the first 30,000 virtual patients and the range of 18.1% to 23.3% over 200 random restarts (Supporting Information C.2).

The calibration data constrain the headline quantity almost entirely through one number, the share of dupilumab nonresponders, which is 35.6% in the reference population. With this share held at its reference value, the deviation limit alone bounds the headline quantity, whose reference value is $p_0 = 21.7\%$, by $\max\{0,\ 1 - (1 - p_0)\Gamma\}$ and $\min\{1,\ p_0\Gamma\}$ under the one-sided limit. Under the two-sided limit, the bounds are $\max\{p_0/\Lambda,\ 1 - (1 - p_0)\Lambda\}$ and $\min\{p_0\Lambda,\ 1 - (1 - p_0)/\Lambda\}$. At every one-sided limit up to 3 and every two-sided limit up to 2, each end of the bounds lay within 0.5 points of these values. Within the nonresponders, the 136 targets thus barely constrained the weights of the virtual patients who respond to the combination. These patients make up 7.7% of the pool. At $\Gamma = 2$, the lower extreme population gives them zero weight. The upper extreme population doubles their share to 15.5%. The absolute standardized differences in the mean log-parameters of the two extreme populations are at most 0.032 (Figure 5(b)). Both meet every tolerance and fit 116 and 114 of the targets, respectively, more closely than the reference population (Figure 5(c)). Their effective sample sizes are 87.5% and 84.2% of the pool. Narrowing the bounds requires data that distinguish these patients from other nonresponders, such as responses to the combination among dupilumab nonresponders. By the design rule at $\Gamma = 2$, none of 75 candidate studies of single drugs, biomarker strata or cross-response between drugs narrowed the worst-case width of the bounds on the headline quantity at realistic sizes (Supporting Information D.3). Even near-perfect precision narrowed it by at most 4.2%.

Nine past problems come from leaving out one drug at a time (Supporting Information D.3). For each drug, we removed its targets, redrew the parameters of its pathway over widened ranges and bounded its EASI-75 rate at the last week reported. The other parameters kept their published distribution, which the original study had fitted with data that included the held-out drug. Exchangeability between these single-drug problems and the headline problem, a combination among nonresponders, is doubtful. Under the compatible criterion, $\Gamma_k^*$ ranged from 1.1 to 1.5, which gives $\hat{\Gamma} = 1.5$. Under the inside criterion, the GBR830 target lay below the lowest rate attainable at any grid value up to $\Gamma = 20$, which gives $\hat{\Gamma} = \infty$. Held-out dupilumab’s mean EASI target also lay below its bounds at every feasible grid value. No limit up to $\Gamma = 20$ removes these mismatches, which point to the model structure or to the parameter ranges of the pool. Because Section 3 showed that the compatible criterion often misses the true mean, we report the whole path of the bounds and use $\Gamma = 2$ as a reference value without a coverage guarantee.

The single-drug data also leave the order of combinations open. Under the one-sided limit, the bounds on the difference between the gains in the week-24 EASI-75 rate from adding IL-22 and IL-31 blockade to IL-13 blockade already spanned zero at $\Gamma = 1.1$ (Supporting Information D.3).

# 5 Discussion

Calibrated bounds replace the choice of one virtual population with the set of populations that the data and a calibrated deviation limit allow. Their width carries information that the error band cannot carry. In the alirocumab model, the bounds were wide where a trial’s own arms left the target loosely constrained, as in CL-1003, and narrow where they constrained it. In the simulation, the band was usually narrower but covered the true mean less often when the model was misspecified or the arms were larger. In the AD model, the bounds showed that the main published prediction rests on the weight of one subgroup, which the single-drug data barely distinguish from other nonresponders.

Earlier bounds over compatible virtual populations used a cap on the weights fixed by the analyst.[15,16] We calibrate the limit on past extrapolation problems with a finite-sample guarantee and test the bounds on held-out trials. We also add a two-level model, a treatment of sampling error and a design rule. In sensitivity analysis for observational studies, the sensitivity parameter is usually varied over a range, benchmarked against observed covariates[49] or bounded from below with randomized trials.[50] For virtual population predictions, past extrapolation problems give a data-based way to choose the limit.

The guarantee, 83% with five past problems, requires the new problem to be exchangeable with the past ones. In the alirocumab application, all past problems involve the same drug and the same extrapolation from Q2W to Q4W dosing. They differ in trial phase, background statin therapy and number of calibration arms. Two of them come from one trial. Exchangeability is therefore an approximation even there. The calibrated limit also rested on one problem and moved with the pool and the reference model. Exchangeability is harder to defend for the AD headline quantity, where each past problem extrapolates to a held-out single drug. More past problems would raise the guarantee, although in the simulation they also widened the bounds. Drug programs that record their extrapolation problems as they arise would build up a calibration set for later predictions.

Other limitations concern the data and the model. Individual patient data would allow constraints on distributions and correlations that arm-level summaries cannot express. With arm-level summaries, the other trials barely narrowed the bounds for a trial without data. The bounds reweight a fixed pool generated by one model structure. They cannot reach outcomes that no admissible reweighting attains, such as the GBR830 target in the AD model up to $\Gamma = 20$. In the alirocumab model, a structural change that the data did not reject moved the lower end for 600 mg Q12W by 15.8 points. The union of the bounds over the structures that the data do not reject would carry this uncertainty into the range. For the LR form, coverage rests on simulation, in which it fell short of the nominal level by as much as 3.1 points. The projection of Proposition 5 has guaranteed coverage but was wider in the simulation.

Natural extensions include inference with guaranteed coverage for the LR form, longitudinal targets, binomial fits to responder counts, several model structures in one analysis and bounds on the value of treatment policies that assign each patient a drug by predicted response.[51,52] Models with many more parameters may need larger pools. Statistical surrogates fitted to model runs at space-filling design points could make such pools affordable.[53-55]

For each key prediction, a virtual population analysis can report the bounds along a path of limits and the calibrated limit with its past problems. It can add the tipping points of the main conclusions, the two extreme populations with their diagnostics and the ranking of candidate studies. These elements give a concrete form to the assessment of alternative assumptions that ICH M15 asks for.[4]

## Acknowledgments

None.

## Conflict of Interest

The authors declare no conflicts of interest.

## Data Availability Statement

The arm-level trial summaries analyzed in this article are publicly available from ClinicalTrials.gov and the cited publications (Supporting Information C). The analysis code and all results are available at Zenodo (https://doi.org/10.5281/zenodo.25308063) and GitHub (https://github.com/xnnba1984/vpop-calibrated-bounds). The virtual patient pools are attached to release v1.0.0 of the GitHub repository.

## Supporting Information

Supporting Information is provided in a separate file.

Supporting Information A. Proofs of Propositions 1 to 5 and a result for a finite pool.

Supporting Information B. Computation and numerical checks: the models and pools, the toy model of Figure 1, the solvers, the design rule, checks of the solvers and the effect of the pool.

Supporting Information C. Data: the trial data of the alirocumab application and the calibration targets and comparison intervals of the AD model.

Supporting Information D. Additional results: past problems, tipping points and sensitivity analyses in the alirocumab model, additional results in the AD model and details of the simulation study.

**Table 1. Approaches to alternative virtual populations.** The rows differ in which populations they consider, what they report for an untested regimen and how far the populations may move from the reference population.

| Approach | Populations considered | Output for an untested regimen | Distance from the reference population |
| --- | --- | --- | --- |
| One calibrated population with resampling[8-11] | One population, resampled | Interval for sampling within that population | Not considered |
| Random restarts[12,13] | A finite set of alternative fits | Range over the set | Set implicitly by the search |
| Bayesian or NLME analysis[14] | Distributions within a parametric family | Posterior or predictive interval | Set by the family and, for Bayesian analysis, the prior |
| Bounds with a fixed cap[15,16] | All reweightings that meet the targets under a cap | Bounds | Cap chosen by the analyst |
| This article | All reweightings that fit the data within a deviation limit | Bounds and the two populations that attain them | Limit calibrated on past extrapolation problems, with a coverage guarantee under exchangeability |

NLME, nonlinear mixed effects.

**Table 2. Calibration of the deviation limit in the simulation study.** Each method sets the limit for a new problem or, for the error band, the half-width around a point prediction. The columns report how often the resulting interval contained the observed estimate and the true mean, its median width and the decisions it supported.

| Setting | Method | Observed estimate inside (%) | True mean inside (%) | Median width (points) | Wrong decisions (%) | Undetermined decisions (%) |
| --- | --- | --- | --- | --- | --- | --- |
| S1 | Inside criterion | 88.7 | 98.2 | 13.1 | 0.5 | 45.2 |
| | Compatible criterion | 40.5 | 50.7 | 5.9 | 2.6 | 1.9 |
| | Error band | 83.3 | 96.4 | 11.7 | 0.5 | 34.6 |
| | Fixed $\Gamma = 2$ | 93.5 | 99.8 | 15 | 0 | 59.4 |
| | Fixed $\Gamma = 3$ | 97.7 | 99.8 | 18.2 | 0 | 80.1 |
| | Oracle | 90.2 | 99.6 | 14.7 | 0 | 46.5 |
| | Arm-holdout rule | 86 | 100 | 10.4 | 0 | 27.5 |
| | One-standard-error rule | 80 | 97.5 | 9.6 | 1.5 | 12 |
| S2 | Inside criterion | 88.7 | 96.7 | 14.2 | 1 | 50.7 |
| | Compatible criterion | 52.4 | 65.7 | 8.6 | 8.1 | 4.5 |
| | Error band | 83.3 | 92.3 | 14.8 | 1.8 | 56.2 |
| | Fixed $\Gamma = 2$ | 91.7 | 99.8 | 14.9 | 0 | 56.3 |
| | Fixed $\Gamma = 3$ | 96.5 | 100 | 18.1 | 0 | 73.6 |
| | Oracle | 89.8 | 99.8 | 14.6 | 0 | 42.3 |
| | Arm-holdout rule | 81.5 | 94.5 | 10.8 | 1.5 | 30 |
| | One-standard-error rule | 71 | 88.5 | 9.7 | 5.5 | 12 |
| S3 | Inside criterion | 87.6 | 94.6 | 16.8 | 0 | 67.9 |
| | Compatible criterion | 32.2 | 39.8 | 7.3 | 0 | 5.9 |
| | Error band | 83.3 | 94.8 | 16 | 0 | 62.3 |
| | Fixed $\Gamma = 2$ | 84.6 | 96.2 | 15.6 | 0 | 63.6 |
| | Fixed $\Gamma = 3$ | 91.6 | 99 | 18.8 | 0 | 87.3 |
| | Oracle | 89.5 | 99.5 | 17.7 | 0 | 71.2 |
| | Arm-holdout rule | 71.5 | 83 | 10.5 | 0 | 19 |
| | One-standard-error rule | 62 | 77 | 10.1 | 0 | 6.5 |

Settings S1 to S3 are described in Section 3. Each setting has 1,200 new problems (200 replicates of six trials, $K = 5$). Limits come from the grid 1, 1.25, 1.5, 2, 2.5, 3, 4, 5, 7, 10 and 20. The error band is the point prediction of the single calibrated population plus or minus its largest absolute error over the five past problems. The oracle uses the new problem’s true $\Gamma_t$, rounded up to the grid of limits. The arm-holdout and one-standard-error rules use only the new problem’s Q2W arms and were evaluated on the first trial of each replicate, 200 new problems per setting. A method that reached no grid value used the bounds at $\Gamma = 20$ (Supporting Information D.4). The decision is whether 300 mg Q4W lowers mean LDL-C by at least 50%. A decision is wrong when it disagrees with the true mean. Widths are in percentage points. Monte Carlo standard errors, with replicates as clusters, are at most 3 points for the percentages over 1,200 new problems and at most 3.5 points for the two within-trial rules. For median widths they are at most 0.5 points, except for the compatible criterion (at most 3.2 points). LDL-C, low-density lipoprotein cholesterol; Q2W, every 2 weeks; Q4W, every 4 weeks.

**Table 3. Held-out Q4W outcomes in the alirocumab model.** Calibrated bounds are compared with error bands that carry the same guarantee and with point predictions, for all six trials and separately for the trials that the original model never used and the trials used to build it.

| Method | Outcomes inside | Mean width (points) | Decisions settled | Wrong decisions |
| --- | --- | --- | --- | --- |
| *All six trials: 12 outcomes, 24 decisions* | | | | |
| Calibrated bounds | 11 | 30.1 | 4 | 0 |
| Band, single calibrated population | 9 | 28.5 | 4 | 1 |
| Band, published population model | 9 | 29.5 | 4 | 0 |
| Point prediction, single calibrated population | – | – | 24 | 4 |
| Point prediction, published population model | – | – | 24 | 5 |
| *Four trials never used by the original model: 7 outcomes, 14 decisions* | | | | |
| Calibrated bounds | 7 | 26.9 | 3 | 0 |
| Band, single calibrated population | 7 | 33.2 | 1 | 0 |
| Band, published population model | 7 | 33.2 | 2 | 0 |
| Point prediction, single calibrated population | – | – | 14 | 0 |
| Point prediction, published population model | – | – | 14 | 1 |
| *Two trials used to build the original model: 5 outcomes, 10 decisions* | | | | |
| Calibrated bounds | 4 | 34.5 | 1 | 0 |
| Band, single calibrated population | 2 | 21.9 | 3 | 1 |
| Band, published population model | 2 | 24.2 | 2 | 0 |
| Point prediction, single calibrated population | – | – | 10 | 4 |
| Point prediction, published population model | – | – | 10 | 4 |

The prediction of the published population model is that of the reference population. A band is a point prediction plus or minus the largest absolute error of that prediction over the past problems. For MSC14864, which has no Q2W arm, the reference population serves as the single calibrated population. The bounds for MSC14864 come from the two-level model at the calibrated pair $(\hat{\Gamma}_0, \hat{\Gamma}_B) = (1.25,2)$. Each outcome supports two decisions, a reduction in LDL-C of at least 40% and of at least 50%. The thresholds for the percent change are thus −40% and −50%. An interval settles a decision when it lies entirely at or below the threshold or entirely above it. A point prediction settles every decision. A decision is wrong when it disagrees with the observed estimate. Dashes mark quantities that do not apply to point predictions. LDL-C, low-density lipoprotein cholesterol; Q2W, every 2 weeks; Q4W, every 4 weeks.

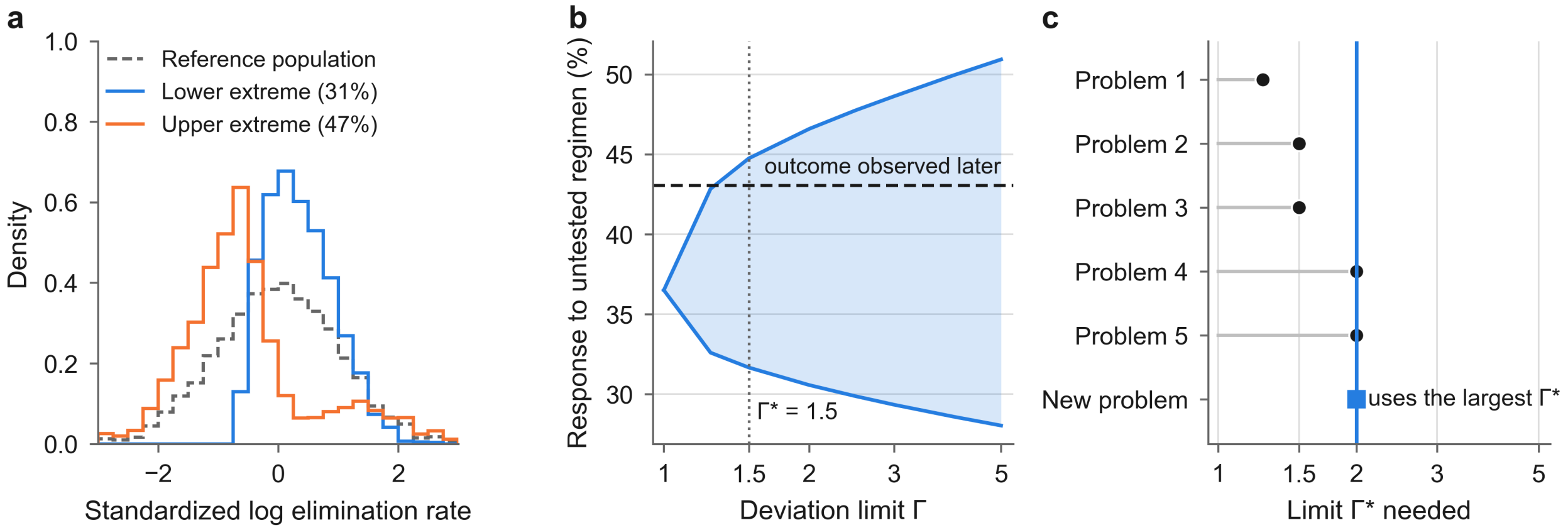

**Figure 1. Calibrated bounds in a toy model.** Virtual patients differ in elimination rate and potency. In each extrapolation problem, the response to a dosing interval of 2 time units is observed and the response to an interval of 4 is predicted (Supporting Information B.1). Panels (a) and (b) show a past problem whose limit $\Gamma_k^*$ is the median of the five. (a) Distribution of the standardized log elimination rate in the reference population and in the two extreme populations at $\Gamma = 2$, which predict responses of 31% and 47%. Both populations fit the response observed at the interval of 2. (b) Bounds on the predicted response as the deviation limit grows. The outcome observed later lies inside the bounds from $\Gamma_k^* = 1.5$ on. (c) Limits $\Gamma_k^*$ needed by five past problems. A new problem uses the largest, $\hat{\Gamma} = 2$. Its bounds of 20.3% to 33.7% contained its observed outcome of 25.3%.

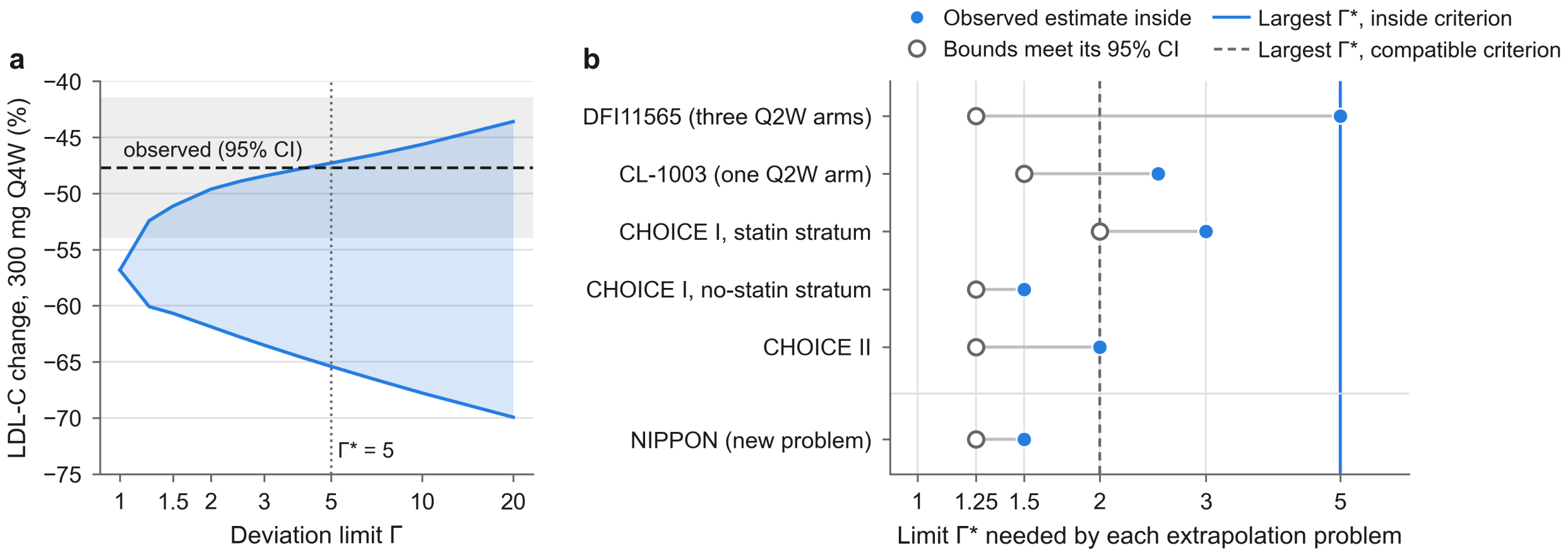

**Figure 2. Calibration of the deviation limit in the alirocumab model.** (a) Bounds on the LDL-C change with 300 mg Q4W in DFI11565 as the deviation limit grows, with the bounds fitted to the trial’s three Q2W arms. The bounds intersect the 95% CI of the observed estimate from $\Gamma = 1.25$ and contain the estimate from $\Gamma = 5$. (b) Limit $\Gamma_k^*$ needed by each past extrapolation problem under the inside and compatible criteria. The largest values, 5 and 2, give $\hat{\Gamma}$ under the two criteria. The bottom row shows NIPPON, a new problem whose limit was set from the five past problems before its Q4W outcomes were examined. CI, confidence interval; LDL-C, low-density lipoprotein cholesterol; Q2W, every 2 weeks; Q4W, every 4 weeks.

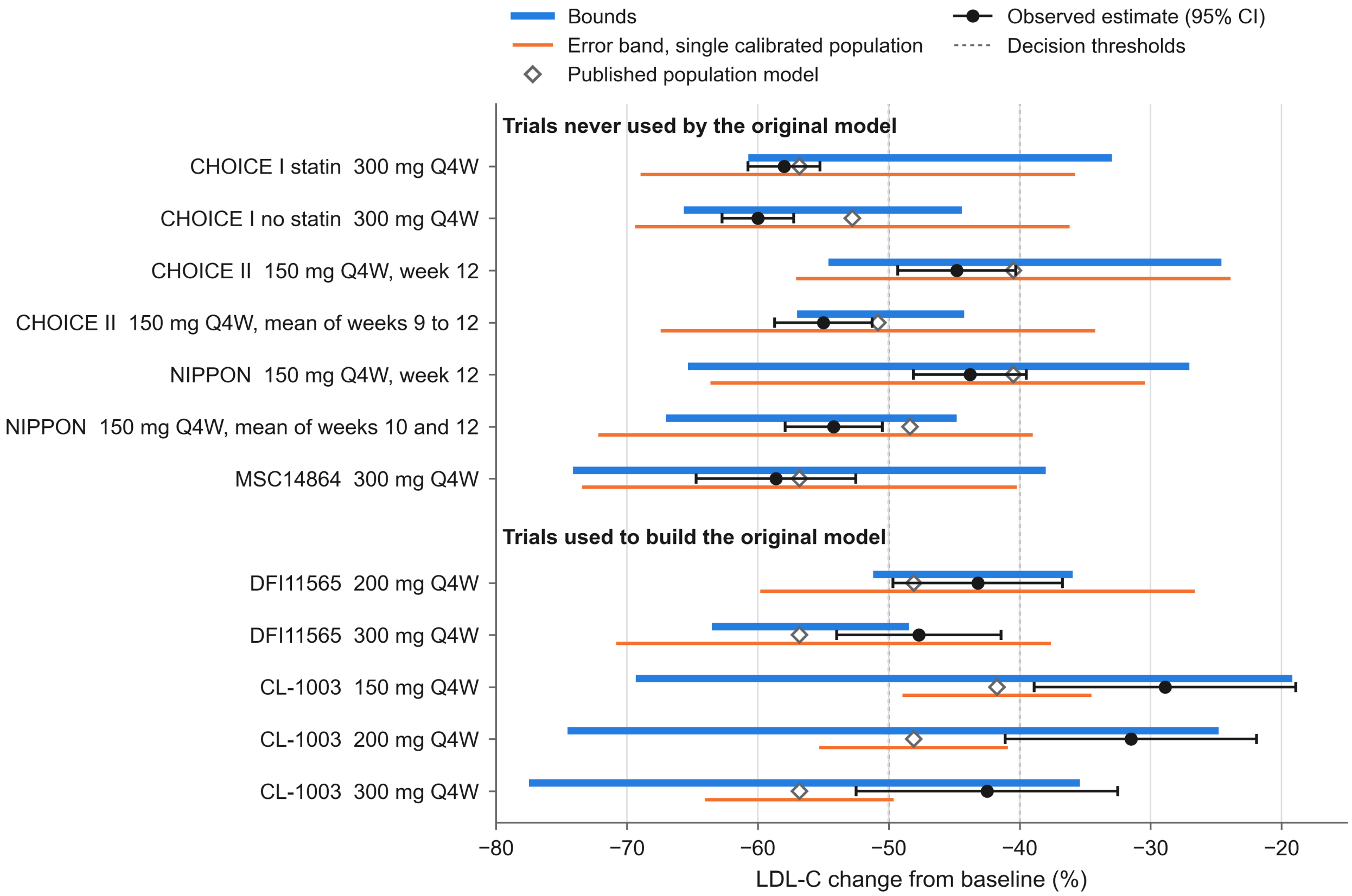

**Figure 3. Held-out Q4W outcomes in the alirocumab model.** Each row compares the bounds for one outcome with the error band of the single calibrated population, the prediction of the published population model and the observed estimate. Bounds are at a limit calibrated on the past problems of the other trials, except for MSC14864, whose bounds come from the two-level model at the calibrated pair $(\hat{\Gamma}_0, \hat{\Gamma}_B) = (1.25,2)$. The upper rows come from the four trials that the original model never used. The lower rows come from the two trials used to build it. Each outcome is the percent change in LDL-C from baseline before the dose at week 12, except for averages over weeks 9 to 12 in CHOICE II and over weeks 10 and 12 in NIPPON. The decision thresholds are reductions in LDL-C of 40% and 50%. The prediction of the published population model is that of the reference population. Table 3 also reports its error band. CI, confidence interval; LDL-C, low-density lipoprotein cholesterol; Q4W, every 4 weeks.

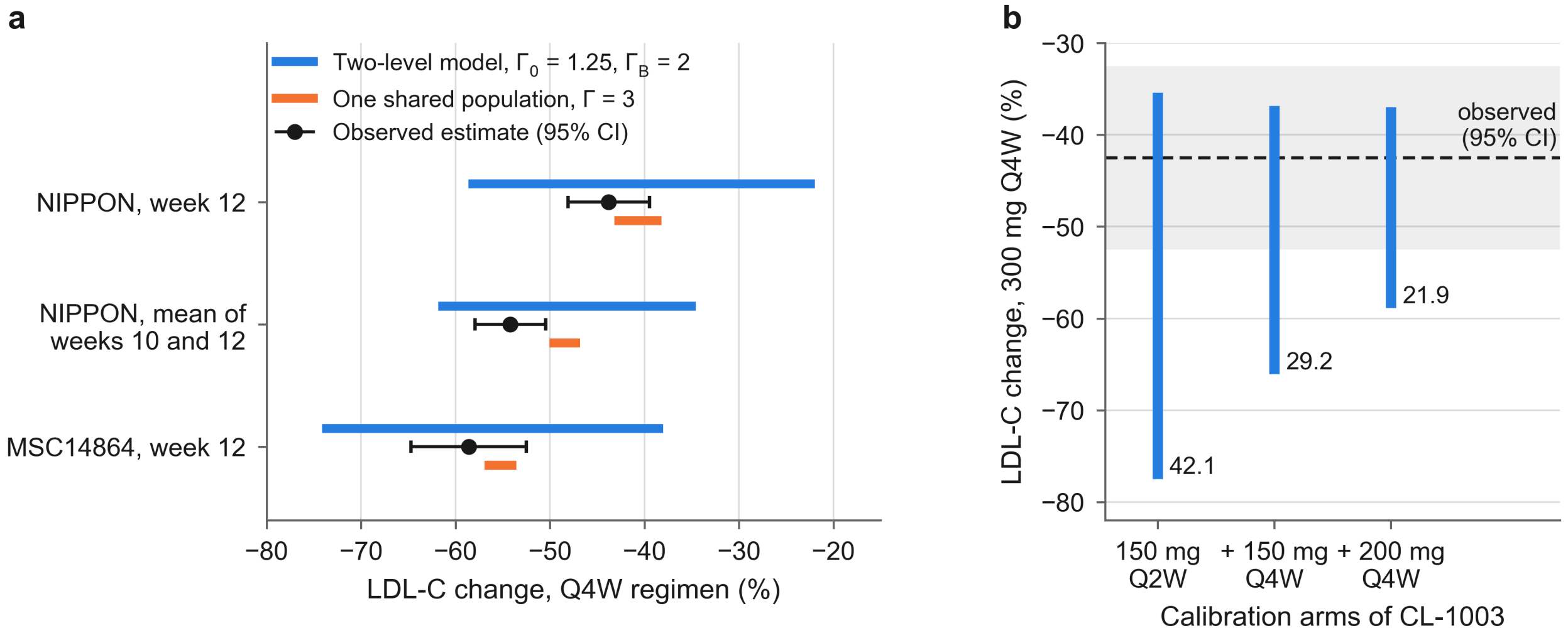

**Figure 4. Trials without data and added arms in the alirocumab model.** (a) Bounds for the NIPPON and MSC14864 outcomes when these trials are treated as new trials without data of their own, from the two-level model at the calibrated pair $(\hat{\Gamma}_0, \hat{\Gamma}_B) = (1.25,2)$ and from one shared population at $\Gamma = 3$. (b) Bounds for 300 mg Q4W in CL-1003 at $\Gamma = 5$ as the trial's 150 mg and then 200 mg Q4W arms are added to its Q2W arm, with widths in percentage points. CI, confidence interval; LDL-C, low-density lipoprotein cholesterol; Q2W, every 2 weeks; Q4W, every 4 weeks.

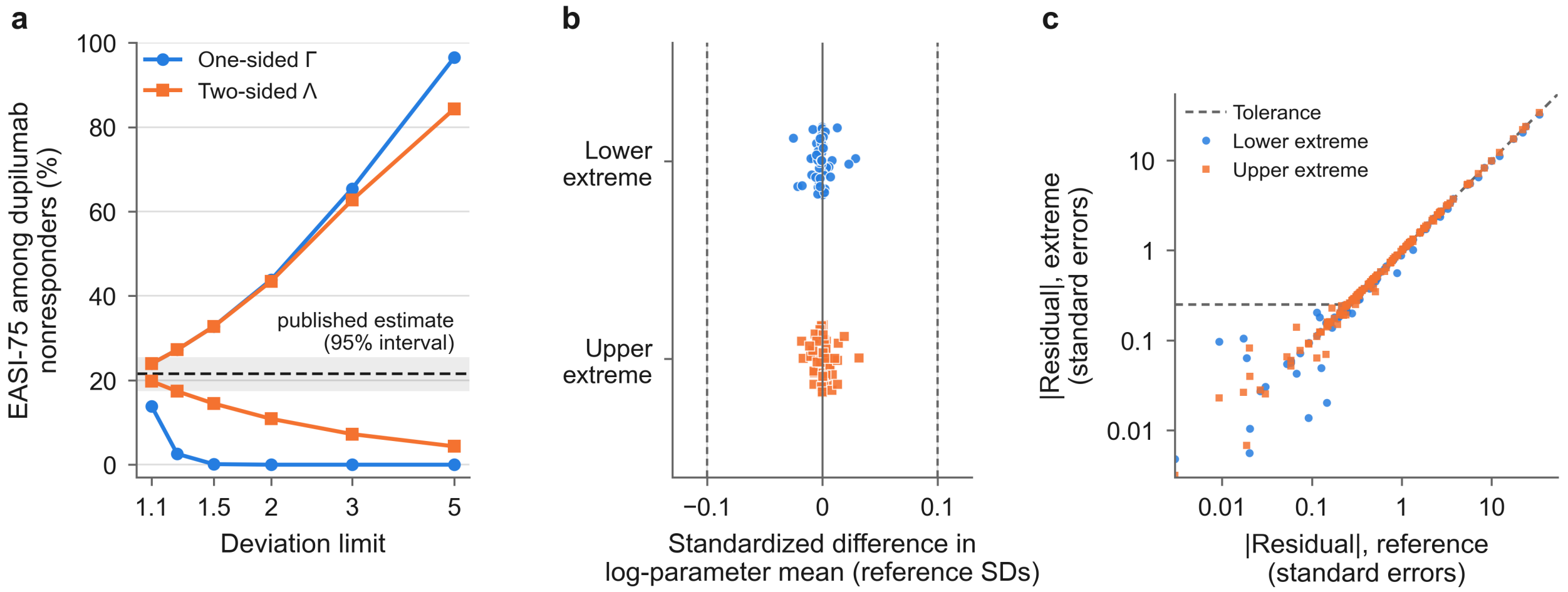

**Figure 5. Bounds on the headline quantity in the QSP model of atopic dermatitis and the two extreme populations.** The headline quantity is the week-24 EASI-75 rate under combined IL-13 and IL-22 blockade among dupilumab nonresponders. (a) Bounds under the one-sided limit $\Gamma$ and the two-sided limit $\Lambda$. (b) Standardized difference in the mean of each of the 51 log-parameters from the reference population in the lower and upper extreme populations at $\Gamma = 2$, which attain the bounds of 0% and 43.8%. Differences are in reference standard deviations (SDs). Dashed lines mark differences of $\pm 0.1$. An absolute difference above 0.1 is a common sign of imbalance (Section 2.1). (c) Absolute residual of each of the 136 calibration targets in the two extreme populations against that in the reference population, in standard errors, on log scales. The tolerance of each target is the larger of its absolute reference residual and 0.25 standard errors. One reference residual below 0.003 is plotted at 0.003. EASI-75, improvement of more than 75% in the Eczema Area and Severity Index; IL, interleukin; QSP, quantitative systems pharmacology.

# Supporting Information

## A Proofs

Section, proposition, table and figure numbers without a letter refer to the main text, whose notation we use. A population is a vector of nonnegative weights $w \in \Delta_N$ that sum to 1 on the pool $\theta_1, \ldots, \theta_N$. The reference population has weights $1/N$. For the one-sided limit $\Gamma \geq 1$, let $S_\Gamma = \{w \in \Delta_N : Nw_i \leq \Gamma \text{ for all } i\}$. The two-sided limit $\Lambda \geq 1$ requires $\Lambda^{-1} \leq Nw_i \leq \Lambda$ for all $i$. Let $G$ be the $N \times J$ matrix with rows $g_i^\top$ and $g(w) = G^\top w$ the vector of fitted summaries. The fit constraint is $g(w) \in C$. Under the box form, $C = \{u : |u_j - m_j| \leq \tau_j \text{ for all } j\}$. Under the likelihood-ratio (LR) form with $Q_{\min}(\Gamma)$ held fixed, $C = \{u : (u - m)^\top V^{-1}(u - m) \leq r^2\}$ with $r^2 = Q_{\min}(\Gamma) + z^2$ and $V$ positive definite. Both sets are nonempty, closed, convex and bounded. The admissible set is $\mathcal{W}(\Gamma) = \{w \in S_\Gamma : g(w) \in C\}$. The target is $\psi(w) = h^\top w$.

### A.1 A lemma on the capped simplex

Write $x_+ = \max(x, 0)$. The conditional value at risk (CVaR) in Lemma A1 is the mean of the largest fraction $1/\Gamma$ of the values $c_1, \ldots, c_N$.

**Lemma A1.** *For $c \in \mathbb{R}^N$ and $\Gamma \geq 1$,*

$$\max_{w \in S_\Gamma} c^\top w = \mathrm{CVaR}_\Gamma(c) = \min_{\eta \in \mathbb{R}} \left\{ \eta + \frac{\Gamma}{N} \sum_{i=1}^{N} (c_i - \eta)_+ \right\}.$$

*If $\eta^*$ attains the minimum, every maximizer puts weight $\Gamma/N$ on each $i$ with $c_i > \eta^*$ and weight 0 on each $i$ with $c_i < \eta^*$.*

*Proof.* The maximization is a feasible and bounded linear program (LP) with dual $\min\{\eta + (\Gamma/N) \sum_i \mu_i : \eta + \mu_i \geq c_i,\ \mu_i \geq 0\}$. For fixed $\eta$ the best choice is $\mu_i = (c_i - \eta)_+$, which gives the one-dimensional problem. Strong duality gives equality of the optimal values. With $\mu_i^* = (c_i - \eta^*)_+$, complementary slackness forces every maximizer to have $w_i = \Gamma/N$ when $c_i > \eta^*$. When $c_i < \eta^*$, the dual constraint is slack and every maximizer has $w_i = 0$. ■

The minimizing $\eta^*$ is a quantile of $c_1, \ldots, c_N$ at level $1 - 1/\Gamma$. Under the two-sided limit, the same argument, with multipliers for the lower bounds $w_i \geq 1/(\Lambda N)$, gives a threshold above which every maximizer puts weight $\Lambda/N$ and below which it puts weight $1/(\Lambda N)$.

### A.2 Proof of Proposition 1

(a) For $\Gamma = 1$, both conditions force $w_i = 1/N$. For $\Gamma > 1$, the weights $R_i = (1/N - w_i/\Gamma)/(1 - 1/\Gamma)$ sum to 1 and satisfy $\Gamma^{-1} w_i + (1 - \Gamma^{-1})R_i = 1/N$. They are nonnegative exactly when $Nw_i \leq \Gamma$ for all $i$. If a subpopulation includes a fraction $\pi_i \in [0,1]$ of each virtual patient $i$, it makes up the fraction $f = N^{-1} \sum_i \pi_i$ of the reference population. Its weights are $w_i = \pi_i/(Nf) \leq 1/(Nf)$, which gives $Nw_i \leq \Gamma$ when $f \geq 1/\Gamma$. Conversely, weights with $Nw_i \leq \Gamma$ are those of the subpopulation with $\pi_i = Nw_i/\Gamma$, which makes up the fraction $1/\Gamma$.

(b) Part (a) with $\Gamma = \Lambda$ gives the upper limit. For $\Lambda > 1$, the weights $R_i' = (w_i - \Lambda^{-1}N^{-1})/(1 - \Lambda^{-1})$ sum to 1 and satisfy $\Lambda^{-1}N^{-1} + (1 - \Lambda^{-1})R_i' = w_i$. They are nonnegative exactly when $Nw_i \geq \Lambda^{-1}$ for all $i$. The case $\Lambda = 1$ is immediate. ■

## A.3 Proof of Proposition 2 and a result for a finite pool

(a) The set $\mathcal{W}(\Gamma)$ is the intersection of the polytope $S_\Gamma$ with the closed convex set $\{w: G^\top w \in C\}$. On this compact convex set, the linear function $\psi$ attains its minimum at some $w^-$ and its maximum at some $w^+$. Along the segment $(1 - t)w^- + tw^+$, which stays in $\mathcal{W}(\Gamma)$, the prediction moves continuously from $\psi^-(\Gamma)$ to $\psi^+(\Gamma)$ and attains every value between them. If $C$ does not change with the limit, as under the box form, then $S_\Gamma \subseteq S_{\Gamma'}$ for $\Gamma \leq \Gamma'$ gives $\mathcal{W}(\Gamma) \subseteq \mathcal{W}(\Gamma')$. The bounds therefore cannot narrow. Under the LR form, $C$ shrinks as $Q_{\min}(\Gamma)$ falls. The bounds then need not be monotone in $\Gamma$.

(b) Let $\sigma_C$ be the support function of $C$. Because $C$ is nonempty, closed and convex, the Fenchel–Moreau theorem gives its indicator function as $\delta_C(u) = \sup_\lambda\{\lambda^\top u - \sigma_C(\lambda)\}$. Hence

$$\psi^+(\Gamma) = \max_{w \in S_\Gamma} \inf_{\lambda \in \mathbb{R}^J} L(w, \lambda), \qquad L(w, \lambda) = (h - G\lambda)^\top w + \sigma_C(\lambda).$$

The function $L$ is linear in $w$ and convex and continuous in $\lambda$, because the bounded set $C$ has a finite Lipschitz support function. Since $S_\Gamma$ is compact and convex, Sion’s minimax theorem exchanges the maximum and the infimum. Lemma A1 then gives $\psi^+(\Gamma) = \inf_\lambda D(\lambda)$ with $D(\lambda) = \sigma_C(\lambda) + \mathrm{CVaR}_\Gamma(h - G\lambda)$. Under the box form, the multipliers of an optimal LP dual solution attain the infimum. Under the LR form, $r^2 > Q_{\min}(\Gamma)$ puts $G^\top w_0$ in the interior of $C$ for the population $w_0$ that attains $Q_{\min}(\Gamma)$. If $C$ contains the ball of radius $\varepsilon > 0$ around $G^\top w_0$, then $\sigma_C(\lambda) \geq \lambda^\top G^\top w_0 + \varepsilon\|\lambda\|$ and $D(\lambda) \geq h^\top w_0 + \varepsilon\|\lambda\|$. The convex function $D$ therefore attains its minimum.

Let $\lambda^*$ attain the minimum, let $\eta^*$ attain the minimum in $\mathrm{CVaR}_\Gamma(h - G\lambda^*)$ and let $w^+$ be any population that attains the upper bound. Since $G^\top w^+ \in C$,

$$h^\top w^+ = (h - G\lambda^*)^\top w^+ + \lambda^{*\top} G^\top w^+ \leq \max_{w \in S_\Gamma}(h - G\lambda^*)^\top w + \sigma_C(\lambda^*) = D(\lambda^*) = h^\top w^+.$$

Equality throughout shows that $w^+$ maximizes $(h - G\lambda^*)^\top w$ over $S_\Gamma$. Lemma A1 gives its weights. Under the box form, some optimal solution of the LP is a vertex, at which $N$ linearly independent constraints are active. One of them is $\mathbf{1}^\top w = 1$. Each two-sided fit constraint contributes at most one, because its two sides are parallel hyperplanes. At least $N - J - 1$ active constraints are therefore bounds $w_i = 0$ or $w_i = \Gamma/N$, which leaves at most $J + 1$ weights strictly between 0 and $\Gamma/N$. ■

For a finite pool, let $h(\theta)$ and $g(\theta)$ be the target value and the calibration quantities of a virtual patient with parameters $\theta$. Let $P_0$ be the distribution of the reference model, with expectation $E_0$ and variance $\mathrm{Var}_0$.

**Proposition A1** (Finite pool). *Let* $\Gamma > 1$. *Assume that (R1) the pool is an independent sample from* $P_0$ *with* $E_0h^2 < \infty$ *and* $E_0\|g\|^2 < \infty$, *(R2)* $C$ *is nonempty, closed, convex and bounded and does not depend on the pool and (R3) some distribution* $P$ *with* $dP/dP_0 \leq \Gamma$ *has* $E_Pg$ *in the interior of* $C$. *Let* $\psi_N^+$ *be the upper bound from a pool of size* $N$, *with* $\psi_N^+ = -\infty$ *when* $\mathcal{W}(\Gamma)$ *is empty. Let* $\psi_\infty^+ = \sup\{E_P h: dP/dP_0 \leq \Gamma,\ E_P g \in C\}$ *and* $F(\lambda, \eta) = \sigma_C(\lambda) + \eta + \Gamma E_0\{(h - \lambda^\top g - \eta)_+\}$. *(a)* $E\,\psi_N^+ \leq \psi_\infty^+$. *(b) If* $F$ *has a unique minimizer* $(\lambda^*, \eta^*)$*, then* $\sqrt{N}(\psi_N^+ - \psi_\infty^+)$ *converges in distribution to the normal distribution with mean 0 and variance* $\Gamma^2 \operatorname{Var}_0\{(h - g^\top \lambda^* - \eta^*)_+\}$.

Let $\psi_\infty^-$ be the infimum over the same distributions. Part (a) applied to $-h$ shows that the lower bound from the pool has expectation at least $\psi_\infty^-$. In expectation over pools, a finite pool therefore understates the width of the bounds.

*Proof.* The densities $\rho = dP/dP_0$ with $0 \leq \rho \leq \Gamma$ and $E_0 \rho = 1$ form a convex set that is compact in the weak-* topology of $L^\infty(P_0)$. Sion’s theorem and the population version of Lemma A1 give $\psi_\infty^+ = \inf_{\lambda,\eta} F(\lambda, \eta)$ with $F = E_0\,\phi$ and

$$\phi(\lambda, \eta; \theta) = \sigma_C(\lambda) + \eta + \Gamma\,(h(\theta) - \lambda^\top g(\theta) - \eta)_+.$$

The minimax step in the proof of Proposition 2(b), which does not need $\mathcal{W}(\Gamma)$ to be nonempty, gives $\psi_N^+ = \inf_{\lambda,\eta} F_N(\lambda, \eta)$ with $F_N = N^{-1} \sum_i \phi\,(\cdot\,; \theta_i)$. Since $E\,F_N = F$ at every fixed $(\lambda, \eta)$, we have $E\,\psi_N^+ \leq \inf_{\lambda,\eta} E\,F_N(\lambda, \eta) = \psi_\infty^+$, which is (a). For (b), the function $\phi(\cdot\,; \theta)$ is Lipschitz with a constant that is square integrable by (R1). Under (R3), the boundedness argument in the proof of Proposition 2(b), applied to $F$, places its minimizers in a bounded set. Uniform convergence of $F_N$ to $F$ on compact sets then places the minimizers of $F_N$ in a fixed compact set with probability tending to one. The central limit theorem for the optimal value of a sample average approximation[1] gives the limit, with variance $\operatorname{Var}_0\{\phi(\lambda^*, \eta^*; \theta)\} = \Gamma^2 \operatorname{Var}_0\{(h - g^\top \lambda^* - \eta^*)_+\}$. ■

In both applications, the fit set depends on the pool through the tolerances of the box form or through $Q_{\min}(\Gamma)$ in the LR form. Condition (R2) then fails. Section B.4 therefore checks the effect of the pool empirically.

## A.4 Proof of Proposition 3

Values $\Gamma_k^* = \infty$ are allowed. For $k = 1, \ldots, K + 1$, let $E_k$ be the event that $\Gamma_k^*$ is strictly larger than all the others. These events are disjoint and, by exchangeability, equally likely. The event $\Gamma_{K+1}^* > \hat{\Gamma} = \max_{k \leq K} \Gamma_k^*$ is $E_{K+1}$. Hence $\Pr(\Gamma_{K+1}^* \leq \hat{\Gamma}) \geq 1 - 1/(K + 1) = K/(K + 1)$. Ties and infinite values need no separate treatment because each $E_k$ requires a strict inequality. If $\Gamma_{K+1}^* \leq \hat{\Gamma} < \infty$, the new problem meets its criterion at the grid value $\hat{\Gamma}$, because $\Gamma_{K+1}^*$ is defined through every larger grid value. If $\hat{\Gamma} = \infty$, reporting the whole range of the outcome estimate meets both criteria. The guarantee does not cover bounds reported at the largest grid value in place of that range. For the error band, the same argument applied to the exchangeable values $A_1, \ldots, A_{K+1}$ gives $\Pr(A_{K+1} \leq \max_{k \leq K} A_k) \geq K/(K + 1)$. On this event, every outcome $Y_{K+1,j}$ of the new problem lies in its band $\hat{y}_{K+1,j} \pm \max_{k \leq K} A_k$. ■

## A.5 Proof of Proposition 4

(a) The variables are the base population $\omega$ and the trial populations $q^1, \ldots, q^T$ and $q^{\text{new}}$, $(T + 2)N$ in all. Under the box form, the simplex constraints, the limits $N\omega_i \leq \Gamma_0$, $q_i^t \leq \Gamma_B \omega_i$ and $q_i^{\text{new}} \leq \Gamma_B \omega_i$, the fit constraints of each trial and the objective $h^\top q^{\text{new}}$ are linear. For a mean target, each bound is therefore the optimal value of an LP over a bounded polytope. When the polytope is nonempty, the bound is attained at an explicit solution.

(b) Every trial population has $q_i^t \leq \Gamma_B \omega_i \leq \Gamma_B \Gamma_0 / N$. The same holds for $q^{\text{new}}$.

(c) If $\Gamma_B = 1$, the entries of $\omega - q^t$ are nonnegative and sum to 0. Hence $q^t = \omega$ for every $t$ and $q^{\text{new}} = \omega$. The problem is then the single-population problem at $\Gamma = \Gamma_0$ with the data of all trials. Under the box form, raising $\Gamma_0$ or $\Gamma_B$ relaxes the limits and leaves the fit constraints unchanged. The bounds therefore cannot narrow. ■

### A.6 Proof of Proposition 5

On the event $\mu \in \mathcal{R}$, which has probability at least $1 - \alpha$, every population that satisfies the deviation limit and $g(w) = \mu$ also satisfies $g(w) \in \mathcal{R}$. The minimum of $\psi$ over the larger set is therefore at most $\psi^-(\mu)$. Its maximum is at least $\psi^+(\mu)$. If no admissible population reproduces $\mu$, the identified set is empty and the containment holds trivially. ■

Under the LR form, $\sigma_C(\lambda) = \lambda^\top m + r \lVert V^{1/2} \lambda \rVert$. For multipliers $\lambda$ fixed before the data are seen, every population in $S_\Gamma$ with $g(w) = \mu$ has $h^\top w = (h - G\lambda)^\top w + \lambda^\top \mu \leq \text{CVaR}_\Gamma(h - G\lambda) + \lambda^\top \mu$. If $m$ is normal with mean $\mu$ and covariance $V$, then $\lambda^\top \mu \leq \lambda^\top m + z \lVert V^{1/2} \lambda \rVert$ with probability $\Phi(z)$. Because $r = \{Q_{\min}(\Gamma) + z^2\}^{1/2} \geq z$, the value $D(\lambda)$ is then an upper confidence bound for $\psi^+(\mu)$ with level at least $\Phi(z)$. The LR form chooses $\lambda$ from the data, which this argument does not cover. Section 3 therefore assesses its coverage by simulation.

## B Computation and numerical checks

### B.1 Models, pools and the toy model

We implemented the model of alirocumab, proprotein convertase subtilisin/kexin type 9 (PCSK9) and low-density lipoprotein cholesterol (LDL-C) from the equations, the parameter table and the three covariate relationships of the final model of Nolain and colleagues.[2] No code was published with the model. We converted doses with a molecular weight of 146 kDa, which the publication does not state. We ignored the absorption lag of 0.0283 days. Each virtual patient has nine random effects with the published variances, on the log or logit scale. Each patient also has a lognormal baseline total PCSK9 concentration with mean 7.66 nM and standard deviation 3.06 nM, the values reported for the modeling dataset. The pool of 100,000 virtual patients was drawn with seed 1. The main alirocumab analyses use its first 30,000 patients and the simulation study its first 20,000. Each patient was simulated with and without a statin by the fourth-order Runge–Kutta method with a step of 0.1 days. For a typical patient, with all random effects at zero and the median baseline PCSK9 of 6.99 nM reported in the original publication, our steady-state LDL-C troughs and peaks differed by at most 6.2 percentage points from those digitized from its Figure 4.

We reimplemented the quantitative systems pharmacology (QSP) model of atopic dermatitis (AD)[3] and checked its equations and the order of its 51 parameters line by line against the authors’ public code. We wrote the effect of each drug as a vector of inhibition fractions on eight targets, which allows any combination of drugs. For 40 virtual patients, 10 interventions and 14 time points, the reimplementation agreed with the authors’ code to within 0.0003 percentage points of improvement in the Eczema Area and Severity Index (EASI). The two never disagreed on EASI-75 status, an improvement of more than 75%. The pool of 100,000 virtual patients was drawn with seed 1 from the published distribution. Some analyses use its first 30,000 patients.

In the toy model of Figure 1, virtual patient $i$ has independent standard normal parameters $\theta_{i1}$ and $\theta_{i2}$, half-maximal effective concentration $\mathrm{EC}_{50,i} = 0.6\exp(0.5\theta_{i1})$ and elimination rate $k_i = 0.35\exp(0.5\theta_{i2})$. Under unit doses every $\tau$ time units, its steady-state trough concentration is $c_i(\tau) = e^{-k_i\tau}/(1 - e^{-k_i\tau})$. Its response is $100\,c_i(\tau)/\{c_i(\tau) + \mathrm{EC}_{50,i}\}$ percent, observed at $\tau = 2$ and predicted at $\tau = 4$. A pool of 5,000 virtual patients was drawn with seed 20261206. In each problem, the true population tilts the reference with weights proportional to $\exp(\beta_1\theta_{i1} + \beta_2\theta_{i2})$, with $(\beta_1, \beta_2)$ equal to $(0.2, 0.3)$, $(-0.4, 0.5)$, $(0.5, -0.4)$, $(0.25, 0.7)$ and $(-0.6, -0.5)$ for the five past problems and $(0.3, 0.45)$ for the new problem. The observed response and the outcome carry independent normal errors with a standard deviation of 2 percentage points. The bounds use the box form with a tolerance of 3.92 percentage points.

## B.2 Solvers

For a mean target under the box form, each bound is the optimal value of an LP, which we solved with a primal–dual interior-point method of the Mehrotra predictor–corrector type. Its main cost per iteration is one product of the $J \times N$ constraint matrix with its transpose. We report the dual objective, which is an outer value of the bound by weak duality. For a ratio target, Dinkelbach’s method[4] solves a sequence of LPs with objective $\sum_i w_i (a_i - tb_i)$ and updates $t$ to the ratio at each solution. The final ratio is attained by an admissible population and is therefore an inner value. The multipliers of the last LP give an outer value. In the AD application, the median time per bound on one processor thread was 3.6 seconds over 252 bounds on whole-population rates and 10.2 seconds over 98 bounds on ratio targets.

Under the LR form, we standardize the calibration quantities as $\tilde{g}_{ij} = (g_{ij} - m_j)/s_j$, collect them in the matrix $\tilde{G}$ and write $\tilde{C}$ for the correlation matrix of the summaries. Then

$$Q_{\min}(\Gamma) = -2 \min_{u \in \mathbb{R}^J} \left\{ \frac{1}{2} u^\top \tilde{C} u + \mathrm{CVaR}_\Gamma(-\tilde{G}u) \right\},$$

$$\psi^+(\Gamma) = \min_{\lambda \in \mathbb{R}^J} \left\{ r\,(\lambda^\top \tilde{C} \lambda)^{1/2} + \mathrm{CVaR}_\Gamma(h - \tilde{G}\lambda) \right\},$$

with $r^2 = Q_{\min}(\Gamma) + z^2$. The second expression is the dual of Proposition 2(b) in standardized units. Each CVaR is computed exactly by sorting (Lemma A1). We minimized over $\lambda$ by a quasi-Newton method, first with the positive part smoothed and then on the exact objective. Any $\lambda$ gives an outer value of the bound. The threshold weights of Proposition 2(b) at the final $\lambda$ give an inner value. Every $u$ gives a lower bound on $Q_{\min}(\Gamma)$. Wolfe’s minimum-norm-point algorithm[5] gives a population whose fit is an upper bound. The lower end is the negative of the upper bound for $-h$. The single calibrated population minimizes $\sum_i (Nw_i - 1)^2$ subject to every standardized residual lying between $-1.96$ and 1.96, with no deviation limit.

Applying Lemma A1 first to each trial population and then to the base population gives the duals of the two-level model of Section 2.3. For trial $t$, let $u_t$ and $\lambda_t$ be the multipliers of its summaries, $\eta_t$ a scalar threshold and $\tilde{g}_{ti}$ the standardized calibration quantities of virtual patient $i$. The vectors $u$, $\lambda$ and $\eta$ collect these over the trials. Let $\tilde{C}$ be the joint correlation matrix of the summaries and $r^2 = Q_{\min} + z^2$. For a new trial with threshold $\eta_{\text{new}}$ and target values $h_i$,

$$Q_{\min} = -2\min_{u,\eta} \left\{ \frac{1}{2} u^\top \tilde{C} u + \sum_t \eta_t + \Gamma_B \, \text{CVaR}_{\Gamma_0}(d^Q) \right\},$$

$$\psi^+ = \min_{\lambda,\eta,\eta_{\text{new}}} \left\{ r \, (\lambda^\top \tilde{C} \lambda)^{1/2} + \sum_t \eta_t + \eta_{\text{new}} + \Gamma_B \, \text{CVaR}_{\Gamma_0}(d^\psi) \right\},$$

where $d_i^Q = \sum_t (-u_t^\top \tilde{g}_{ti} - \eta_t)_+$ and $d_i^\psi = \sum_t (-\lambda_t^\top \tilde{g}_{ti} - \eta_t)_+ + (h_i - \eta_{\text{new}})_+$. The grid has $\Gamma_0 \in \{1,1.25,1.5,2,3,5\}$ and $\Gamma_B \in \{1,1.25,1.5,2,3\}$. To calibrate the pair, each past problem in turn plays the new trial, with the model fitted to all pre-dose summaries of the other 21 of the 22 trial populations other than NIPPON and MSC14864. These summaries come from arms dosed every 2 or 4 weeks (Q2W or Q4W). We scan the pairs downward in the order of Section 2.3, starting at $(5,3)$. The pair needed by a problem is the smallest pair at and above which all its outcomes lie inside the bounds. It is $(1,1)$ if no outcome falls outside and $\infty$ if one falls outside at $(5,3)$.

## B.3 Design rule

Each summary of a candidate study is the mean of a simulated patient-level quantity $x$, for example the percent change in LDL-C under the candidate regimen at a given week. In a population with weights $w$, its expected value is $\bar{x}_w = \sum_i w_i x_i$. With $n$ patients per arm, its sampling variance is $\sum_i w_i (x_i - \bar{x}_w)^2/n$. Summaries measured on the same patients have the weighted covariance matrix divided by $n$. The three populations of Section 2.4 are the two extreme populations for the target at the limit in use and a central population. For alirocumab, the central population is the single calibrated population. We added the standardized summaries of the candidate to the calibration data and recomputed the LR-form bounds at $\Gamma = 5$. For AD, the central population is the reference population. We added a box constraint for each summary of the candidate at $\Gamma = 2$, with a tolerance of 1.96 standard errors at realistic study sizes or near-perfect tolerances of 1 point for rates and 2% of the value for products. In both applications, the worst-case width of a candidate is the largest width of the bounds over the three populations.

## B.4 Numerical checks and the effect of the pool

Table B1 reports the numerical checks of the box, LR and two-level computations. The headline quantity of the AD model is the week-24 EASI-75 rate under combined interleukin (IL)-13 and IL-22 blockade among patients who do not reach EASI-75 on dupilumab, the dupilumab nonresponders. At $\Gamma = 2$, HiGHS[6] had not returned a bound on it after more than 30 hours. Computations used Python 3.12.7 with NumPy 1.26.4, SciPy 1.13.1 and Numba 0.60.0.

**Table B1. Numerical checks of the solvers.** Each row compares two computations of the same quantity, by two methods, by the inner and outer values of one method or in a limiting case.

| Check | Problems | Largest discrepancy |
| --- | --- | --- |
| *Box form* | | |
| Interior point against HiGHS, random problems | 12 problems with 2,000 or 4,000 weights and 20 or 60 constraints | $8 \times 10^{-9}$ |
| Interior point against HiGHS, AD model | 11 bounds on 30,000 patients at $\Gamma = 1.25$, 1.5 and 2 | $1.6 \times 10^{-5}$ points |
| Outer against inner value of Dinkelbach’s method, AD model | 98 bounds on ratio targets, 100,000 patients | $1.3 \times 10^{-4}$ points |
| *LR form* | | |
| Dual method against interior point, one calibration arm | 18 bounds on 100,000 patients | $1.2 \times 10^{-5}$ points |
| Outer against inner value of the dual method, alirocumab model | 3 targets at $\Gamma = 1.5$, 2, 3 and 5, both ends, 100,000 patients, five arms | $6.2 \times 10^{-4}$ points |
| Upper against lower bound on $Q_{\min}$, alirocumab model | 1,161 values | $1.6 \times 10^{-6}$ of the value |
| *Two-level model, LR form* | | |
| Dual method against HiGHS with the residuals fixed and against a cutting-plane method | 24 bounds on 1,500 patients and 32 bounds on 600 patients, three trials | 0.022 and $1.1 \times 10^{-3}$ points |
| Dual method against one-level bounds in the limiting cases $\Gamma_B \to 1$ and $\Gamma_0 = 1$ | 20,000 patients | $1.6 \times 10^{-5}$ and $1.5 \times 10^{-7}$ points |

Discrepancies are in percentage points of the EASI-75 rate in the AD model and of LDL-C change in the alirocumab model. The random problems have no units. An inner value is the prediction of an admissible population. For an upper end, an inner value is at most the exact bound and an outer value at least the exact bound. AD, atopic dermatitis; EASI-75, improvement of more than 75% in the Eczema Area and Severity Index; LDL-C, low-density lipoprotein cholesterol; LR, likelihood ratio.

Bounds computed on the pool carry Monte Carlo error. For a linear target and a fit set that does not depend on the pool, Proposition A1(b) gives the asymptotic standard error of the upper end. We estimated it by the standard deviation over the pool of $\Gamma(h_i - g_i^\top \lambda^* - \eta^*)_+$ at the fitted multipliers, divided by $\sqrt{N}$, and used $-h$ for the lower end. With the tolerances held fixed, these standard errors at $\Gamma = 2$ had medians of 0.01 and 0.08 points at the lower and upper ends and a maximum of 0.2 points over 18 whole-population EASI-75 rates under single drugs and combinations, bounded with the headline quantity on 100,000 patients. Because the tolerances depend on the pool, we also recomputed the bounds on the first 30,000 patients. With the tolerances of the full pool, the upper end of the headline quantity at $\Gamma = 2$ was 45% on these patients, against 43.8% on 100,000. In the alirocumab application, redrawing baseline PCSK9 on the same random effects moved the calibrated limit from 5 to 4 (Section D.2).

# C Data

## C.1 Alirocumab trials

Each summary in the alirocumab analyses is an arm-level mean percent change in calculated LDL-C from baseline with its standard error, taken from the results posted on ClinicalTrials.gov.[7] Unless stated otherwise, it was measured before the dose at week 12. The analyses cover 21 trials (Tables C1 and C2). Twenty of them give 25 Q2W outcomes from 23 trial populations. Six give 12 held-out Q4W outcomes, among them MSC14864, the only trial without a Q2W arm. The two CHOICE I strata and the groups of OPTIONS I and OPTIONS II defined by the background statin and its dose enter as separate trial populations. All values are least-squares means except that of MSC14864. Its standard error is the reported standard deviation of 25.1 points divided by $\sqrt{65}$, the square root of its number of patients. Values come from the on-treatment analysis for CHOICE I, CHOICE II, CL-1003, DFI11565, DFI11566 and MSC14864 and from the intention-to-treat analysis for the other 15 trials. We modeled the CHOICE II outcome averaged over weeks 9 to 12 as the mean of the predicted values at weeks 9, 10, 11 and 12. NIPPON reported the mean of its week 10 and week 12 values, which we modeled as the mean of the predicted values at these weeks. NIPPON enrolled patients on non-statin lipid-lowering therapy, diet alone or atorvastatin 5 mg. It was modeled without a statin.

**Table C1. Calibration outcomes of the alirocumab application.** Arms dosed every 2 weeks.

| Trial | NCT number | Background | Regimen and outcome | $n$ | Mean change, % (SE) |
| --- | --- | --- | --- | --- | --- |
| ALTERNATIVE | NCT01709513 | No statin | 75 mg Q2W | 126 | −47 (1.9) |
| CHOICE I, no-statin stratum | NCT01926782 | No statin | 75 mg Q2W | 37 | −53.9 (2.7) |
| CHOICE I, statin stratum | NCT01926782 | Statin | 75 mg Q2W | 75 | −47.3 (2.8) |
| CHOICE II | NCT02023879 | No statin | 75 mg Q2W | 115 | −51.5 (1.6) |
| CL-1003 | NCT01266876 | Statin | 150 mg Q2W | 16 | −67.9 (4.9) |
| COMBO I | NCT01644175 | Statin | 75 mg Q2W | 205 | −46.3 (1.8) |
| COMBO II | NCT01644188 | Statin | 75 mg Q2W | 467 | −51.2 (1.3) |
| DFI11565 | NCT01288443 | Statin | 50 mg Q2W | 30 | −39.6 (3.2) |
| DFI11565 | NCT01288443 | Statin | 100 mg Q2W | 31 | −64.2 (3.1) |
| DFI11565 | NCT01288443 | Statin | 150 mg Q2W | 29 | −72.4 (3.2) |
| DFI11566 | NCT01288469 | Statin | 150 mg Q2W, week 8 | 29 | −66.2 (3.5) |
| EAST | NCT02715726 | Statin | 75 mg Q2W | 403 | −57.1 (1.4) |
| FH I | NCT01623115 | Statin | 75 mg Q2W | 322 | −43.5 (1.4) |
| FH II | NCT01709500 | Statin | 75 mg Q2W | 166 | −43.8 (1.8) |
| HIGH FH | NCT01617655 | Statin | 150 mg Q2W | 71 | −46.9 (3.2) |
| J-IVUS | NCT02984982 | Statin | 75 mg Q2W | 93 | −64.5 (1.8) |
| JAPAN | NCT02107898 | Statin | 75 mg Q2W | 143 | −64.2 (1.1) |
| KT | NCT02289963 | Statin | 75 mg Q2W | 97 | −57.9 (2.2) |
| LONG TERM | NCT01507831 | Statin | 150 mg Q2W | 1,530 | −63.3 (0.7) |
| MONO | NCT01644474 | No statin | 75 mg Q2W | 52 | −48.1 (2.6) |
| NIPPON | NCT02584504 | No statin | 150 mg Q2W | 53 | −70.1 (2.3) |
| OPTIONS I, atorvastatin 20 mg | NCT01730040 | Statin | 75 mg Q2W | 55 | −48.4 (3.8) |
| OPTIONS I, atorvastatin 40 mg | NCT01730040 | Statin | 75 mg Q2W | 46 | −50.5 (3.2) |
| OPTIONS II, rosuvastatin 10 mg | NCT01730053 | Statin | 75 mg Q2W | 48 | −49.6 (4.1) |
| OPTIONS II, rosuvastatin 20 mg | NCT01730053 | Statin | 75 mg Q2W | 53 | −32.3 (5.2) |

Mean change is the mean percent change in LDL-C from baseline, measured before the dose at week 12 unless another time is given. Background is the therapy with which the population was modeled. LDL-C, low-density lipoprotein cholesterol; $n$, number of patients; NCT number, ClinicalTrials.gov identifier; Q2W, every 2 weeks; SE, standard error.

**Table C2. Held-out outcomes of the alirocumab application.** Arms dosed every 4 weeks.

| Trial | NCT number | Background | Regimen and outcome | $n$ | Mean change, % (SE) |
|---|---|---|---|---|---|
| *Held-out Q4W outcomes, trials never used by the original model* | | | | | |
| CHOICE I, statin stratum | NCT01926782 | Statin | 300 mg Q4W | 302 | −58 (1.4) |
| CHOICE I, no-statin stratum | NCT01926782 | No statin | 300 mg Q4W | 141 | −60 (1.4) |
| CHOICE II | NCT02023879 | No statin | 150 mg Q4W | 57 | −44.8 (2.3) |
| CHOICE II | NCT02023879 | No statin | 150 mg Q4W, mean of weeks 9 to 12 | 57 | −55 (1.9) |
| NIPPON | NCT02584504 | No statin | 150 mg Q4W | 54 | −43.8 (2.2) |
| NIPPON | NCT02584504 | No statin | 150 mg Q4W, mean of weeks 10 and 12 | 54 | −54.2 (1.9) |
| MSC14864 | NCT03415178 | Statin | 300 mg Q4W | 65 | −58.6 (3.1) |
| *Held-out Q4W outcomes, trials used to build the original model* | | | | | |
| DFI11565 | NCT01288443 | Statin | 200 mg Q4W | 28 | −43.2 (3.3) |
| DFI11565 | NCT01288443 | Statin | 300 mg Q4W | 30 | −47.7 (3.2) |
| CL-1003 | NCT01266876 | Statin | 150 mg Q4W | 15 | −28.9 (5.1) |
| CL-1003 | NCT01266876 | Statin | 200 mg Q4W | 16 | −31.5 (4.9) |
| CL-1003 | NCT01266876 | Statin | 300 mg Q4W | 15 | −42.5 (5.1) |

Mean change and background are defined as in Table C1. LDL-C, low-density lipoprotein cholesterol; $n$, number of patients; NCT number, ClinicalTrials.gov identifier; Q4W, every 4 weeks; SE, standard error.

## C.2 Calibration targets and comparison intervals of the AD model

The 136 calibration targets of the AD model come from the original study.[3] The first 26 are the mean and the coefficient of variation of baseline EASI and 12 biomarkers. Because the coefficient of variation is not linear in the weights, we replaced it by the second moment $u^2(1 + v^2)$, where $u$ is the mean and $v$ the coefficient of variation. The other 110 targets are the mean EASI and the EASI-75 rate at 55 drug-weeks of placebo and the nine drugs. The original study reports these drug-weeks only in a figure, as a normalized percent improvement $e$ in EASI. We read the 55 values of $e$ from Figure 1 of its preprint,[8] using its Figure 3b for points hidden behind other markers. We estimate the reading error at about 1 percentage point, or 1.5 points for hidden points. Following the original supplement, we converted $e$ to a mean EASI of $29.3(100 - e)/100$ and an EASI-75 rate of $0.0104e^2 + 0.0187e + 0.4157$ percent. All EASI-75 targets are therefore derived values. The standard error of an efficacy target depends on the sizes of the drug and placebo arms of the drug’s trial. The original study does not report the study size for the 12 baseline biomarkers, for which we assumed 20 patients.

The published interval of the headline quantity, 17.4% to 25.5%, came from repeated virtual trials of 1,000 patients drawn from the original virtual population. The resampling interval repeats this construction on the reference population, with the 2.5th and 97.5th percentiles of the prediction over 1,000 samples of 1,000 patients drawn with replacement from the first 30,000 patients. Each of 200 restarts maximized a random linear combination of the 51 standardized log-parameters, with standard normal coefficients, over the populations admissible at $\Gamma = 2$ under the tolerances of Section 4.2, which are slightly looser than the reference residuals alone. The range over restarts runs from the smallest to the largest prediction of the 200 resulting populations. On all 100,000 patients, these populations had a median effective sample size of 50% of the pool.

# D Additional results

Further result tables are in the public archive named in the Data Availability Statement of the main text.

## D.1 Past problems and tipping points in the alirocumab model

The calibrations in this section used the LR form with $z = 1.96$, the pool of 30,000 virtual patients and the grid 1, 1.25, 1.5, 2, 2.5, 3, 4, 5, 7, 10 and 20. A problem met a criterion at a grid value only if all its outcomes did. Under the inside criterion, the five past problems needed limits of 5 for DFI11565, 2.5 for CL-1003, 3 and 1.5 for the statin and no-statin strata of CHOICE I and 2 for CHOICE II. Under the compatible criterion, they needed 1.25, 1.5, 2, 1.25 and 1.25. NIPPON, assessed as a new problem and modeled without a statin, needed 1.5 under the inside criterion and 1.25 under the compatible criterion. It did not enter the calibration.

Table D1 gives five conclusions about regimens outside the calibration data, with the bounds fitted to the five Q2W arms of the phase 2 trials DFI11565, CL-1003 and DFI11566. All five held up to $\Gamma = 10$, twice $\hat{\Gamma}$. With the bounds fitted to the three Q2W arms of DFI11565 alone, the tipping points were the same.

**Table D1. Tipping points of five conclusions in the alirocumab model.** Prediction of the reference population, bounds at two limits and the tipping point of each conclusion.

| Conclusion | Reference | $\Gamma = 2$ | $\Gamma = 4$ | $\Gamma^{\dagger}$ |
| --- | --- | --- | --- | --- |
| C1. 300 mg Q4W lowers LDL-C less than 150 mg Q2W | 9.1 | 6.5 to 16.7 | 4.1 to 20.7 | ≥50 |
| C2. 300 mg Q4W lowers LDL-C by at least 40% | −56.8 | −61.5 to −49.4 | −64.4 to −46.9 | ≥50 |
| C3. 300 mg Q8W lowers LDL-C by less than 30% | −20.2 | −23.2 to −9.4 | −25.3 to −6.3 | 10 |
| C4. 600 mg Q12W lowers LDL-C by less than 30% | −12.7 | −16.7 to −3.6 | −19.7 to −1.9 | 20 |
| C5. 600 mg Q8W lowers LDL-C by less than 50% | −36.1 | −39.6 to −20.6 | −43.6 to −15.9 | 10 |

C1 is the week-12 percent change with 300 mg Q4W minus that with 150 mg Q2W, in percentage points. It holds while the lower end is above 0. The other values are percent changes in LDL-C from baseline. C2 concerns week 12 and holds while the upper end is at or below −40%. C3 to C5 concern week 24 and hold while the lower end is above −30%, −30% and −50%. All values are measured before the dose with a statin as background. The tipping point $\Gamma^{\dagger}$ is the largest value on the grid 1.25, 1.5, 2, 2.5, 3, 4, 5, 6, 8, 10, 15, 20, 30 and 50 up to which the conclusion holds at every grid value. A value of ≥50 means that it holds on the whole grid. LDL-C, low-density lipoprotein cholesterol; Q2W, Q4W, Q8W and Q12W, every 2, 4, 8 and 12 weeks.

The design rule started from the 150 mg Q2W arm of DFI11565 at $\Gamma = 5$. Each of its four candidate studies had 30, 100 or 300 patients. They were a 200 mg or a 150 mg Q4W arm measured before the dose at week 12, a single 150 mg dose measured at weeks 4, 6 and 8 and a 300 mg arm every 8 weeks (Q8W) measured before the dose at week 24. For 300 mg Q4W, whose bounds were 34.6 points wide, they would narrow the worst-case width by 40% to 55%, 29% to 39%, 32% to 44% and 16% to 20%, respectively. For 600 mg every 12 weeks (Q12W), whose bounds were 36.6 points wide, they would narrow the worst-case width by 22% to 32%, 28% to 39%, 44% to 59% and 52% to 69%.

## D.2 Sensitivity analyses in the alirocumab model

Table D2 summarizes the checks. The redrawn pool kept the random effects of the 30,000 virtual patients and drew their baseline PCSK9 again. On it, the upper end of the DFI11565 bounds for 300 mg Q4W at $\Gamma = 4$ was −47.67%, just above the observed −47.7%. On the main pool, it was −47.78%. The three alternative reference models took pharmacodynamic parameters from Figure 4 and supplementary Table S1 of the original publication.[2] Alternative 1 lowered the LDL-C turnover rate $k_{\text{out}}$ from 0.26 to 0.215 per day and the Hill coefficient from 11.6 to 5.38. It also set the typical half-maximal inhibitory concentration ($\text{IC}_{50}$) to 0.892 times its published value. Alternative 2 changed $k_{\text{out}}$ alone. Alternative 3 changed the Hill coefficient and $\text{IC}_{50}$ alone. Each model had its own pool, built like the redrawn pool. The five other sets of past problems merged the two CHOICE I strata, removed DFI11565 and CL-1003, made both changes, matched past and held-out problems on the number of Q2W arms or added NIPPON as a sixth problem except for its own outcomes. For DFI11565, the only problem with three Q2W arms, matching kept all other problems. In every set, the pair of the two-level model for MSC14864 was calibrated on all past problems of the set.

Each of 16 structural parameters was changed in turn in both directions, by a factor of 0.8 or 1.2 or, for bioavailability and maximal inhibition, by 0.3 on the logit scale. All changes were simulated on the same pool of 20,000 virtual patients, with the bounds fitted to the five Q2W arms of the phase 2 trials at $\hat{\Gamma} = 5$. Only a 20% increase in $\text{IC}_{50}$ made the model incompatible with these data ($Q_{\min} = 41.7$ against 11.1, the 95% quantile of $\chi^2_5$). A 20% decrease in $\text{IC}_{50}$ fitted them better than the published value ($Q_{\min} = 1.6$ against 3.2). It lowered the lower end for 600 mg Q12W from −20.9% to −36.7%. Every other compatible change moved the ends for 600 mg Q12W by at most 2 points.

Under the two-level model, the five past problems needed the pairs $(\Gamma_0, \Gamma_B)$ of $(1.25,1.25)$ for DFI11565, $(1.25,2)$ for CL-1003, $(1,1.25)$ and $(1.5,1.25)$ for the statin and no-statin strata of CHOICE I and $(1,1.25)$ for CHOICE II. The calibrated pair $(1.25,2)$ thus rests on CL-1003.

**Table D2. Sensitivity analyses in the alirocumab model.** Each row changes one element of the main analysis.

| Check | Result |
| --- | --- |
| Without DFI11565 among the past problems | The calibrated limit was 3 (inside) and 2 (compatible). |
| Baseline PCSK9 redrawn on the same random effects | The calibrated limit was 4 (inside) and 2 (compatible). |
| All 100,000 virtual patients of the main pool | The calibrated limit was 5 (inside) and 2 (compatible). |
| Alternative reference models 1, 2 and 3 | The calibrated limit was $\infty$, 7 and 20 (inside) and 1.5, 2 and 1.5 (compatible). At the inside-criterion limits, the leave-one-problem-out bounds were compatible with all 9 held-out outcomes and contained 8 under every model. |
| Each arm replaced by its difference from the placebo arm of the same trial or stratum | The calibrated limit was 5 (inside) and 2 (compatible), as without the correction. |
| Five other sets of past problems | The bounds contained all 7 never-used outcomes under two sets and 6 under three. The outcome outside the bounds was compatible with them. |
| Two-level model fitted to the 25 Q2W outcomes of 23 trial populations | The model was rejected at every $\Gamma_0$ up to 5 when $\Gamma_B$ was 1 ($P < 10^{-53}$) or 1.25 ($P \leq 0.043$). At $\Gamma_B = 1.5$, it fitted from $\Gamma_0 = 1.25$ ($Q_{\min} = 27.6$, $P = 0.33$). |
| Each of 16 structural parameters changed in turn in both directions | Over the 31 compatible changes, the ends for 300 mg Q4W at $\hat{\Gamma} = 5$ moved by at most 2.2 points, against as much as 12.5 for the prediction of the reference population. |

Inside and compatible name the criterion of Section 2.2 behind the calibrated limit $\hat{\Gamma}$. A limit of $\infty$ means that a past problem failed the criterion at 20, the largest grid value. In the leave-one-problem-out checks, each past problem in turn plays the new problem, with its limit set by the other four and its bounds computed at $\Gamma = 20$ when that limit is $\infty$. The five past problems have 9 held-out Q4W outcomes. Never-used outcomes are the 7 held-out outcomes of the four trials that the original model never used. The $P$ values refer to the $\chi^2$ distribution with 25 degrees of freedom. Q2W, every 2 weeks; Q4W, every 4 weeks.

## D.3 Additional results in the AD model

In the leave-one-drug-out check, each of the nine drugs of the calibration set served in turn as a past problem, with its targets removed. The log-parameters of its target pathway were redrawn uniformly on $[a - 1, a + 2]$, where $[a, a + 1]$ is the interval over which the original study searched for the mean of the parameter’s logarithm. Lebrikizumab and tralokinumab shared one redrawn pool. The bounds on the drug’s EASI-75 rate at its last week with a target used the first 30,000 patients of the redrawn pool, the tolerances of Section 4.2 and the one-sided limit on the grid 1.1, 1.25, 1.5, 2, 3, 5, 10 and 20 (Table D3). Under the box form, the bounds cannot narrow as $\Gamma$ grows. Their union over the grid is therefore the interval at $\Gamma = 20$. Bounds on mean EASI, computed in the same way, missed the dupilumab target even under the compatible criterion. That target, 5.9 with a 95% confidence interval half-width of 0.6, lay below the bounds of 6.6 to 7.2 at $\Gamma = 20$ and thus below the bounds at every grid value at which the fit constraint had a solution.

**Table D3. Leave-one-drug-out calibration for the EASI-75 rate in the AD model.** Bounds at the largest grid value, $\Gamma = 20$, and the limit $\Gamma_k^*$ needed by each held-out drug under the two criteria.

| Held-out drug | Pathway (redrawn parameters) | Week | Target rate ± 95% CI half-width | Bounds | Compatible criterion | Inside criterion |
| --- | --- | --- | --- | --- | --- | --- |
| Dupilumab | IL-4 (b1, b7, k10) | 24 | 68.5 ± 3.5 | 63 to 93.4 | 1.5 | 5 |
| Lebrikizumab | IL-13 (b2, b8) | 16 | 59.5 ± 10.4 | 51.1 to 64.1 | 1.5 | 10 |
| Tralokinumab | IL-13 (b2, b8) | 16 | 38.3 ± 7.3 | 22.9 to 58.3 | 1.5 | 1.5 |
| Nemolizumab | IL-31 (b5, d2) | 16 | 32.7 ± 9.2 | 22.7 to 68.2 | 1.1 | 1.25 |
| Tezepelumab | TSLP (k25) | 16 | 27.6 ± 10.8 | 22.2 to 32 | 1.1 | 1.1 |
| GBR830 | OX40L (b9) | 12 | 24.3 ± 14.3 | 26.3 to 64.5 | 1.5 | ∞ |
| Fezakinumab | IL-22 (k2, b4, d6) | 20 | 35.4 ± 16.1 | 22.9 to 79.6 | 1.1 | 1.1 |
| Secukinumab | IL-17 (b3, d5) | 16 | 24.3 ± 17.9 | 18.8 to 34.9 | 1.1 | 1.1 |
| rIFNg | IFN-γ (d7, k9) | 12 | 35 ± 12.5 | 22.9 to 66.2 | 1.25 | 1.25 |

Rates are in percent and CI half-widths in percentage points. Target rates are derived values (Section C.2). An entry of ∞ means that the criterion does not hold at $\Gamma = 20$. Parameter names follow the original study. AD, atopic dermatitis; CI, confidence interval; EASI-75, improvement of more than 75% in the Eczema Area and Severity Index; IFN-γ, interferon gamma; IL, interleukin; OX40L, OX40 ligand; rIFNg, recombinant IFN-γ; TSLP, thymic stromal lymphopoietin.

The tolerances of Section 4.2 depend on the pool through the residuals of the reference population. Tolerances of 1.96 standard errors plus the error of the original model’s fit for each kind of target do not. With all 136 targets, no population met them at $\Gamma$ or $\Lambda$ of 1.5, 2, 3 or 5. The original study weighted the targets before week 8 one tenth as much as later ones. With the 90 targets at baseline and from week 8 onward, the bounds on the headline quantity contained the published 21.6% and the bounds under the tolerances of Section 4.2 at each of these limits, for example 0% to 55.1% against 0% to 43.8% at $\Gamma = 2$.

In the reference population, the whole-population week-24 EASI-75 rate under IL-13 and IL-22 blockade exceeded that under IL-13 and IL-31 blockade by 3 points. This difference is the difference between the gains from adding IL-22 and IL-31 blockade to IL-13 blockade. Under the one-sided limit, its bounds were −0.3 to 5 points at $\Gamma = 1.1$ and −3.1 to 9 points at $\Gamma = 2$.

The design rule of Section 2.4 evaluated 75 candidate studies for the headline quantity at $\Gamma = 2$ on all 100,000 virtual patients, each adding one summary to the calibration data. Thirty-two candidates measured the week-16 EASI-75 rate under one of four drugs among patients above the median of one of eight baseline biomarkers, with 50 patients per stratum. Twenty-eight measured the product of two baseline biomarker levels in 80 biopsies. Six measured the week-24 EASI-75 rate of 60 dupilumab nonresponders switched to one of six other drugs. Three measured the share of 100 patients that responded to both dupilumab and one of three other drugs. The remaining six measured the week-16 rate of improvement of more than 50% or 90% in EASI under one of three drugs, at the sizes of the original trials. With a tolerance of 1.96 standard errors at these sizes, no candidate narrowed the worst-case width of 43.8 points. With near-perfect precision, 1 point for rates and 2% of the value for products, only switching dupilumab nonresponders to fezakinumab narrowed it, by 4.2% of the width.

## D.4 Simulation study

In settings S1 to S3 of the calibration study of Section 3, each arm drew 30 patients with replacement from the true population of its trial. Its observed estimate was the sample mean, with the standard error from the sample standard deviation. In S1 and S2, the score of virtual patient $i$ was built from a vector $x_i$ that holds the nine random effects and the logarithm of baseline PCSK9, each standardized. In S1, the score was $u^\top x_i$, with $u$ uniform on the unit sphere for each trial. In S2, it was $\pm(d_i + 0.3e_i)$, with a random sign for each trial. Here $d_i$ is the sum of the standardized drug clearance, PCSK9 degradation rate and logarithm of baseline PCSK9, scaled to standard deviation 1. The perturbation is $e_i = v^\top x_i/\sqrt{10}$, with standard normal $v$ drawn for each trial. In S3, the true population was $1 - a_t$ times the reference population plus $a_t$ times a fixed population, with $a_t$ uniform on $[0,1]$ and true limit $1 + 3a_t$. The fixed population has the smallest reduction in LDL-C with 300 mg Q4W at a one-sided limit of 4 among populations that keep the three Q2W arm means within 0.01 standard errors of their reference values. In S1 to S3, the true mean met the 50% threshold in 97.4%, 91.2% and 100% of new problems. The arm-holdout and one-standard-error rules were evaluated on the first trial of each replicate. A method that reached no grid value used the bounds at $\Gamma = 20$, which carry no guarantee. This happened in 31, 40 and 75 of the 1,200 new problems in S1 to S3 for the inside criterion, in 5, 8 and 7 of the 200 for the arm-holdout rule and in 2, 2 and 4 for the one-standard-error rule.

Table D4 repeats S1 with one change at a time. In the first, each new problem asked about 600 mg Q12W at week 24, for which each trial drew one more arm of 30 patients. The limit $\hat{\Gamma}$ and the half-width of the error band still came from the 300 mg Q4W outcomes of the other five trials. In the second, the true outcomes came from the model with its Hill coefficient of inhibition lowered by 20%, from 11.6 to 9.28. The bounds still used the reference model. In the third, each arm had 100 patients. In the fourth, each of 100 replicates generated 22 trials. For $K = 2$, 5, 10 and 20, we used 7 groups of 3 trials, 3 of 6, 2 of 11 and 1 of 21, respectively. Each trial of a group in turn served as the new problem, with the other $K$ as past problems.

**Table D4. Calibration study under further settings.** Each setting changes one feature of S1. The bounds use the LR form and the inside criterion. The band is the error band of the single calibrated population.

| Setting | Guarantee | True mean in bounds | Observed estimate in bounds | Median width of bounds | True mean in band | Observed estimate in band | Median width of band |
| --- | --- | --- | --- | --- | --- | --- | --- |
| S1, as in Table 2 | 83.3 | 98.2 | 88.7 | 13.1 | 96.4 | 83.3 | 11.7 |
| 600 mg Q12W at week 24 | — | 98.2 | 93.7 | 13.5 | 98.5 | 89.4 | 11.7 |
| Hill coefficient 20% lower | 83.3 | 97.7 | 89.1 | 14.6 | 93.2 | 83.3 | 13.7 |
| 100 patients per arm | 83.3 | 97.6 | 92.8 | 7.9 | 92.7 | 83.3 | 6.9 |
| *22 trials per replicate* | | | | | | | |
| $K = 2$ | 66.7 | 96.5 | 80.7 | 10.3 | 87.5 | 66.7 | 8.2 |
| $K = 5$ | 83.3 | 98.4 | 88.6 | 13.9 | 96.7 | 83.3 | 11.9 |
| $K = 10$ | 90.9 | 99.5 | 93.1 | 16.1 | 98.9 | 90.9 | 14.5 |
| $K = 20$ | 95.2 | 99.9 | 96.2 | 18.7 | 99.8 | 95.2 | 17.4 |

The guarantee and the four containment rates are in percent, the rates over new problems. Widths are in percentage points of LDL-C change. The guarantee of Proposition 3, $K/(K + 1)$ for $K$ past problems with $K = 5$ in the first four settings, concerns the observed estimate and assumes that the new and past problems are exchangeable. The dash marks the change of target, under which they are not. New problems number 2,100, 1,800, 2,200 and 2,100 in the settings with 22 trials per replicate and 1,200 in the other settings. Monte Carlo standard errors, which treat replicates as clusters, are at most 1.1 points for the percentages. For the median widths, from 2,000 bootstrap resamples of replicates, they are at most 0.6 points, except 1.4 for the bounds with the 600 mg Q12W target. LDL-C, low-density lipoprotein cholesterol; LR, likelihood ratio; Q12W, every 12 weeks.

The sampling-error study used as calibration data the means of the three Q2W arms of one trial, 50, 100 and 150 mg with a statin at week 12, on the first 20,000 virtual patients. Its targets were 300 mg Q4W at week 12 and 600 mg Q12W at week 24. Two least favorable truths, LF+ and LF−, keep the three arm means at their reference values and attain the upper or the lower bound for the target at $\Gamma = 2$. Their true values were −53.4% and −60.4% for 300 mg Q4W and −5.5% and −19.8% for 600 mg Q12W. Each arm had 30 or 100 patients, with 500 replicates for each combination of target, truth and arm size. The study compared the box form with 1.96 standard errors per arm, the LR form with $z = 1.96$ and the projection of Proposition 5 with $\mathcal{R}$ the nominal 95% confidence ellipsoid of the three arm means. At LF+, the upper end covered the true value if it was at least that value. At LF−, the lower end covered it if it was at most that value. A replicate with an empty fit region counted as not covered. Over the eight combinations, this end covered the true value in 94.4% to 99.4% of replicates under the box form, 94.4% to 98.2% under the LR form and 96.8% to 99.6% under the projection. For 300 mg Q4W, the median width of the LR bounds was 10.8% to 13.2% smaller than that of the box bounds. The projection was 13.8% to 19.6% wider than the LR bounds. For 600 mg Q12W, these differences were 1.9% to 2.6% and 4.3% to 5.1%.